\documentclass[11pt,a4paper]{article}
\usepackage[utf8]{inputenc}
\usepackage[T1]{fontenc}
\usepackage{amsmath,amssymb}
\usepackage{graphicx}
\usepackage{booktabs}
\usepackage{longtable}
\usepackage{placeins}
\usepackage{xcolor}
\usepackage{geometry}
\usepackage[numbers,sort&compress]{natbib}
\usepackage[colorlinks=true,linkcolor=blue,citecolor=blue,urlcolor=blue]{hyperref}
\usepackage{authblk}
\usepackage[compat=1.1.0]{tikz-feynman}
\newcommand{\todo}[1]{}
\newcommand{\BR}{\mathcal{B}}
\newcommand{\Hsuep}{H\to\text{SUEP}}
\newcommand{\Ntrk}{N_\text{trk}}
\newcommand{\mphi}{m_{\phi_D}}
\newcommand{\TD}{T_D}
\newcommand{\abinv}{\,\text{ab}^{-1}}
\newcommand{\GeV}{\,\text{GeV}}

\title{Soft unclustered energy patterns from Higgs boson decays at the FCC-ee}
\author[1]{A.~Senol\thanks{\href{mailto:senol_a@ibu.edu.tr}{senol\_a@ibu.edu.tr}}}
\author[1]{H.~Denizli\thanks{\href{mailto:denizli_h@ibu.edu.tr}{denizli\_h@ibu.edu.tr}}}
\affil[1]{Department of Physics, Bolu Abant Izzet Baysal University, 14280, Bolu, T\"{u}rkiye}
\date{\today}

\begin{document}
\maketitle

\begin{abstract}
Strongly coupled hidden sectors with a large 't~Hooft coupling can produce soft unclustered energy
patterns (SUEPs), which consist of high-multiplicity, nearly isotropic sprays of soft particles. At hadron colliders
such signatures are notoriously difficult to trigger on and to separate from pile-up and QCD
backgrounds. We study the sensitivity of the FCC-ee to exotic Higgs boson decays to SUEPs in
$e^+e^-\to ZH$ with $Z\to\ell^+\ell^-$ ($\ell=e,\mu$) at $\sqrt{s}=240\GeV$ and $10.8\abinv$.
The signal is simulated consistently with the official FCC-ee winter2023 samples, and the analysis is
performed in the FCCAnalyses framework with the IDEA detector described by Delphes. Using the
recoil-mass tag of the Higgs boson and the charged-particle multiplicity and sphericity in the Higgs
boson rest frame, we obtain expected 95\% confidence level upper limits on $\BR(\Hsuep)$ between
$2.8\times10^{-5}$ and $2.8\times10^{-3}$ over the 207 benchmark points of the CMS searches, with
dark-meson masses $\mphi=1$--$8\GeV$, temperatures $\TD/\mphi=0.25$--$4$ and three dark-photon decay
scenarios. The search is nearly background free, with limits of $(3$--$5)\times10^{-5}$, whenever the
dark shower contains on average more than about 17 dark mesons. Compared with the expected CMS limits for
the same signal models, the sensitivity is better by at least a factor of 9 for the lightest and coldest
showers, where the CMS gluon-fusion search is most sensitive. For $\mphi\ge2\GeV$ the gain is at least a
factor of 40, and for $\TD\ge\mphi$, a region where the LHC searches have almost no sensitivity, it reaches
two to six orders of magnitude.
\end{abstract}

\section{Introduction}
\label{sec:intro}

Hidden-valley scenarios~\cite{Strassler:2006im} extend the Standard Model (SM) by a confining dark
sector that couples to the SM through a portal, e.g.\ the Higgs boson. When the dark sector is
strongly coupled over a wide range of scales, collinear emissions are not enhanced and the dark
shower produces a large number of soft dark hadrons emitted nearly isotropically in the rest frame of
the decaying mediator~\cite{Knapen:2016hky}. Their decays back to SM particles yield a soft
unclustered energy pattern (SUEP), with many low-momentum charged particles distributed broadly in
solid angle. Such a signature resembles pile-up rather than jets~\cite{Knapen:2016hky,Asadi:2026review}.
Soft and isotropic new-physics signals hidden in the underlying event were discussed
in Ref.~\cite{Harnik:2008ax}. SUEP-like final states can also originate from quirks~\cite{Curtin:2025ngf}
or, within the SM, from QCD instantons~\cite{Khoze:2019jta}. Reviews of dark showers and of the
corresponding searches are given in Refs.~\cite{Albouy:2022cin,Cohen:2017pzm,CMS:2024zqs}.

At the LHC, CMS has searched for SUEPs in gluon-fusion production of a scalar
mediator~\cite{CMS:2024nca}, also with data scouting~\cite{CMS:2026scouting}, and in $VH$
production~\cite{CMS:2026vh}. ATLAS has searched for SUEPs in final states with muons~\cite{ATLAS:2026suep}. The
searches are limited by trigger thresholds and by the large QCD and pile-up backgrounds. These limitations have motivated studies of track-based and machine-learning triggers~\cite{DiPetrillo:2022nsz,DiPetrillo:2022qsb,Chhibra:2023tyf},
data scouting~\cite{Born:2023vll}, unsupervised search strategies~\cite{Barron:2021btf} and event-isotropy
observables~\cite{Cesarotti:2020hwb,Cesarotti:2020ngq}. For the Higgs boson as mediator, ATLAS reports an upper limit on the branching fraction of about
$0.2\%$~\cite{ATLAS:2026suep}.

An $e^+e^-$ Higgs factory is well suited to this signature. Events are recorded without trigger bias
and without pile-up, and the Higgs boson is tagged independently of its decay through the mass
recoiling against a $Z\to\ell^+\ell^-$ decay. The FCC-ee~\cite{FCC:2025fsr1} plans to
collect $10.8\abinv$ at $\sqrt{s}=240\GeV$, which corresponds to about $1.5\times10^5$ $\ell^+\ell^-H$ events.
Exotic Higgs boson decays at lepton colliders have been studied in general
terms~\cite{Liu:2016zki,Alipour-Fard:2018lsf}. Dedicated studies have addressed long-lived hidden-valley
particles at CLIC~\cite{Kucharczyk:2018adf} and dark photons from exotic Higgs boson decays at the
FCC-ee~\cite{Gallen:2026vko}. Confining dark sectors at the FCC-ee have recently been explored in the
semi-visible-jet regime~\cite{Cazzaniga:2025svj} and through angular correlations~\cite{Musumeci:2026fcc},
and dark showers at $B$ factories were studied in Ref.~\cite{Bernreuther:2022jlj}. In this work we estimate the sensitivity of the FCC-ee to $\Hsuep$, using
the official FCC-ee software chain and centrally produced background samples.

The paper is organised as follows. Section~\ref{sec:theory} summarises the theoretical motivation
for SUEPs from Higgs boson decays, and Sect.~\ref{sec:model} describes the phenomenological signal
model and the benchmark grid. The simulation of signal and background events and its validation are
presented in Sect.~\ref{sec:sim}, and the event selection based on the recoil-mass tag, the
charged-particle multiplicity and the sphericity is described in Sect.~\ref{sec:sel}. The
statistical procedure is given in Sect.~\ref{sec:stat}, and the expected limits and their comparison
with the LHC searches are presented in Sect.~\ref{sec:results}. Section~\ref{sec:outlook} discusses
the impact of systematic uncertainties and possible extensions of the analysis, and
Sect.~\ref{sec:conclusions} concludes.

\section{Theoretical framework}
\label{sec:theory}

In hidden-valley
models~\cite{Strassler:2006im,Albouy:2022cin} the SM is extended by a sector charged under a new gauge
group, e.g.\ $SU(N_D)$ with dark quarks, that is neutral under the SM gauge interactions and
confines at a scale $\Lambda_D$. The two sectors communicate through a portal. The Higgs boson is a
particularly well-motivated mediator, since the operator $|H|^2$ is the lowest-dimension gauge-invariant
SM operator and can couple to a dark-sector operator $\mathcal{O}_D$ directly or through mixing with
a dark scalar~\cite{Strassler:2006qa}. Because the SM Higgs boson width is only about $4\,\text{MeV}$,
even a weak coupling of this kind can lead to a sizeable exotic branching fraction $\BR(H\to\text{dark})$.
The combination of the Higgs boson couplings measured at the LHC constrains decays to undetected
final states to $\BR<0.16$ at 95\% confidence level~\cite{CMS:2022dwd}, which leaves ample room for
such decays.

In a QCD-like dark sector the gauge coupling is small at the
mediator mass scale, so the dark parton shower is dominated by soft and collinear emissions and the
final state consists of a few collimated dark jets. The situation is qualitatively different when
the 't~Hooft coupling $\lambda_D=g_D^2N_D$ is large over the whole range of scales between $m_H$ and
$\Lambda_D$, i.e.\ the dark sector is approximately conformal and strongly
coupled~\cite{Strassler:2008bv}. In such a strongly coupled theory,
collinear splittings are not enhanced, and energy is not
retained by a few hard partons. Indeed, studies of strongly coupled conformal theories through gauge/string
duality show that the energy deposited by a localised source is distributed spherically in its rest
frame, with corrections that vanish as $\lambda_D\to\infty$~\cite{Hofman:2008ar,Polchinski:2002jw}.
The energy cascades down to the confinement scale, where the conformal symmetry is broken and the
dark sector hadronises into a large number of dark mesons of mass $\sim\Lambda_D$. In holographic
models the hadron momenta in this regime follow a thermal spectrum with a temperature of the order of
the mass gap~\cite{Hatta:2008tx}. Simplified five-dimensional models interpolate continuously
between such spherical events and jet-like events as the coupling is
reduced~\cite{Cesarotti:2020uod}. The resulting final state, a high-multiplicity and nearly isotropic
spray of soft particles, is the SUEP~\cite{Knapen:2016hky}. For theories in the conformal window, even the
simulation of dark showers with perturbative methods is not yet reliable~\cite{Kulkarni:2025rsl}.

Since the dynamics of the cascade cannot be computed
perturbatively, the SUEP is described phenomenologically by a thermal distribution of dark mesons
$\phi_D$ with a temperature $\TD\sim\Lambda_D$, emitted isotropically in the mediator rest
frame~\cite{Knapen:2016hky}, as detailed in Sect.~\ref{sec:model}. For a Maxwell--J\"uttner distribution the mean
meson energy is
\begin{equation}
  \langle E_\phi\rangle=\mphi\,\frac{K_1(\mphi/\TD)}{K_2(\mphi/\TD)}+3\TD
  \;\to\;
  \begin{cases}
    \mphi+\tfrac32\TD, & \TD\ll\mphi,\\
    3\TD, & \TD\gg\mphi,
  \end{cases}
\end{equation}
where $K_n$ are modified Bessel functions. Energy conservation then fixes the mean multiplicity,
$\langle N\rangle\simeq m_H/\langle E_\phi\rangle$. Cold showers ($\TD\lesssim\mphi$) of light mesons
therefore give the largest multiplicities and the most spherical events, while for $\TD\gg\mphi$ the
multiplicity falls as $m_H/(3\TD)$ and the events become less isotropic. Since $\mphi$ and $\TD$
are both set by $\Lambda_D$, the ratio $\TD/\mphi$ is expected to be of order one in quasi-conformal
hidden sectors.

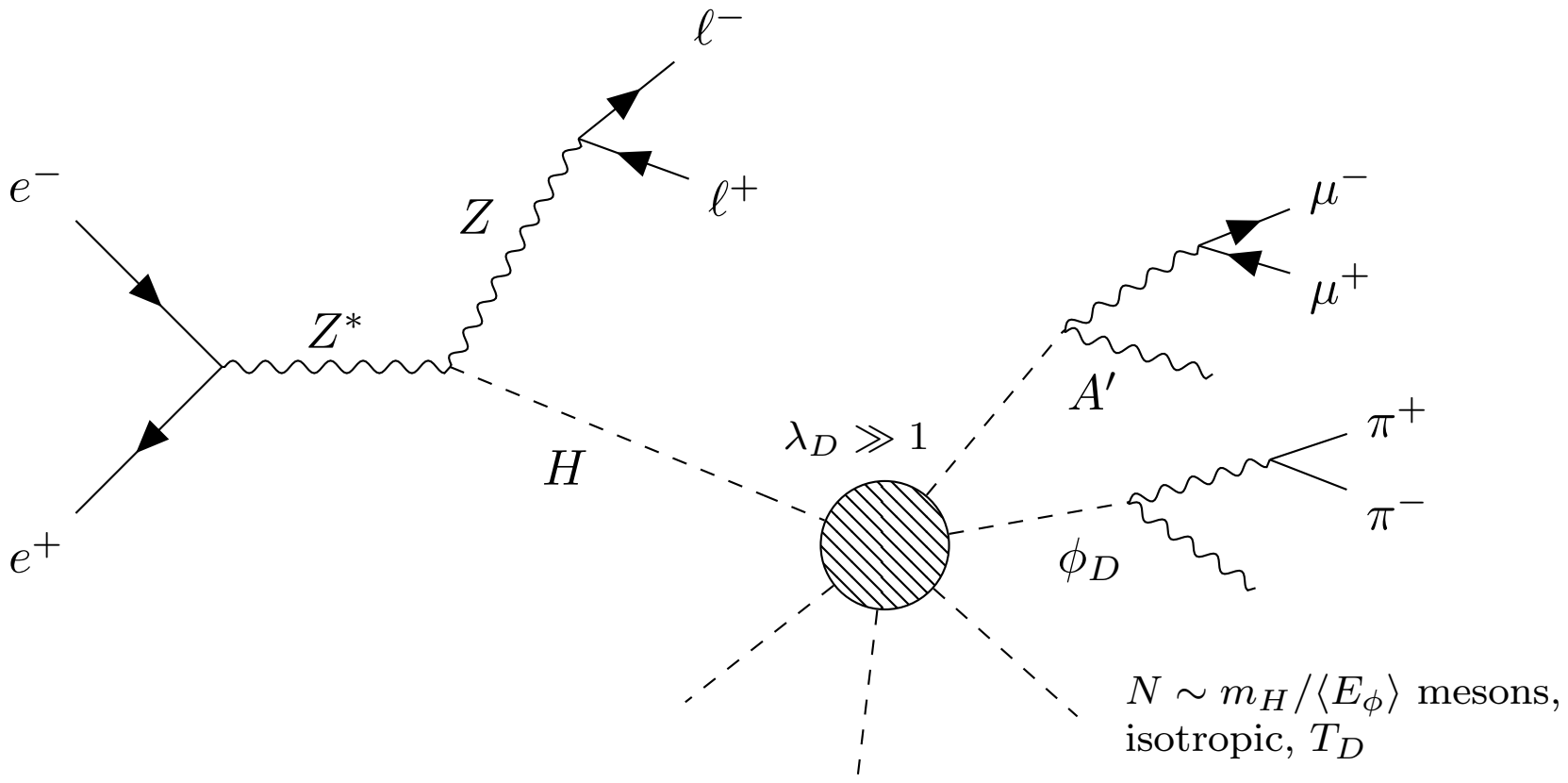
\begin{figure}[!htbp]
  \centering
\begin{tikzpicture}[scale=1.0, every node/.style={font=\small}]
  \begin{feynman}
    \vertex (em) at (-4.2,  1.3) {\(e^-\)};
    \vertex (ep) at (-4.2, -1.3) {\(e^+\)};
    \vertex (a)  at (-2.9,  0);
    \vertex (b)  at (-1.3,  0);
    \vertex (z)  at (-0.4,  1.6);
    \vertex (l1) at ( 0.6,  2.4) {\(\ell^-\)};
    \vertex (l2) at ( 0.7,  1.2) {\(\ell^+\)};
    \vertex (h)  at ( 0.9, -0.9);
    \vertex[blob, minimum size=0.9cm] (d) at (1.75, -1.25) {};
    \vertex (p1) at (3.0,  0.25);
    \vertex (p2) at (3.45, -0.95);
    \vertex (p3) at (3.1, -2.45);
    \vertex (p4) at (1.55, -2.95);
    \vertex (p5) at (0.35, -2.35);
    \vertex (g1) at (3.95,  0.85);
    \vertex (g2) at (4.05, -0.05);
    \vertex (g3) at (4.45, -0.65);
    \vertex (g4) at (4.35, -1.55);
    \vertex (f1) at (4.95,  1.25) {\(\mu^-\)};
    \vertex (f2) at (4.95,  0.55) {\(\mu^+\)};
    \vertex (f3) at (5.35, -0.35) {\(\pi^+\)};
    \vertex (f4) at (5.35, -1.00) {\(\pi^-\)};

    \diagram* {
      (em) -- [fermion] (a) -- [fermion] (ep),
      (a)  -- [boson, edge label=\(Z^*\)] (b),
      (b)  -- [boson, edge label=\(Z\)] (z),
      (z)  -- [fermion] (l1),
      (l2) -- [fermion] (z),
      (b)  -- [scalar, edge label'=\(H\)] (h) -- [scalar] (d),
      (d)  -- [scalar] (p1),
      (d)  -- [scalar, edge label'={\(\phi_D\)}] (p2),
      (d)  -- [scalar] (p3),
      (d)  -- [scalar] (p4),
      (d)  -- [scalar] (p5),
      (p1) -- [photon] (g1),
      (p1) -- [photon, edge label'={\(A'\)}] (g2),
      (p2) -- [photon] (g3),
      (p2) -- [photon] (g4),
      (g1) -- [fermion] (f1),
      (f2) -- [fermion] (g1),
      (g3) -- [plain] (f3),
      (g3) -- [plain] (f4),
    };
  \end{feynman}
  \node[font=\scriptsize] at (1.55, -0.5) {$\lambda_D\gg1$};
  \node[font=\scriptsize, align=left, anchor=west] at (3.3, -2.45) {$N\sim m_H/\langle E_\phi\rangle$ mesons,\\ isotropic, $T_D$};
\end{tikzpicture}
  \caption{Signal process: Higgsstrahlung $e^+e^-\to ZH$ with $Z\to\ell^+\ell^-$, followed by the
    decay of the Higgs boson into a strongly coupled dark sector ($\lambda_D\gg1$) that hadronises
    into $N$ dark mesons $\phi_D$ emitted isotropically with temperature $\TD$. Each dark meson
    decays to two dark photons, $\phi_D\to A'A'$, which decay to SM particles through kinetic
    mixing; only some of the decays are shown.}
  \label{fig:feynman}
\end{figure}

To be observable, the dark mesons must decay back to SM
particles. We follow the benchmark of Refs.~\cite{Knapen:2016hky,CMS:2024nca}, in which the
pseudoscalar $\phi_D$ decays to a pair of dark photons $A'$. The dark photon couples to the SM through
kinetic mixing with the photon, $\mathcal{L}\supset-\tfrac{\epsilon}{2}F'_{\mu\nu}F^{\mu\nu}$, and hence decays to all kinematically accessible electrically charged final states. The branching fractions are fixed by $m_{A'}$, and below $1\GeV$ the
decays to $e^+e^-$, $\mu^+\mu^-$ and $\pi^+\pi^-$ dominate~\cite{Ilten:2018crw}. We assume $\epsilon$ large enough for all decays to be prompt. The
complete process studied here is shown in Fig.~\ref{fig:feynman}.

\section{Signal model}
\label{sec:model}

We use the phenomenological SUEP model of Ref.~\cite{Knapen:2016hky}, as implemented in the
SUEP generator~\cite{SUEPgenerator} employed by the LHC searches. In the Higgs boson rest frame the
decay produces $N$ identical dark pseudoscalar mesons $\phi_D$ of mass $\mphi$ whose momenta follow a
relativistic Boltzmann (Maxwell--J\"uttner) distribution of temperature $\TD$,
\begin{equation}
  \frac{dN}{d^3p} \propto \exp\!\left(-\frac{\sqrt{p^2+\mphi^2}}{\TD}\right),
\end{equation}
emitted isotropically. Mesons are added until their summed energy reaches $m_H$; the momenta are then
balanced by subtracting the mean three-momentum and rescaled by a common factor to conserve
energy~\cite{SUEPgenerator}. Each dark meson decays promptly to two dark photons, $\phi_D\to A'A'$,
which decay to SM particles via kinetic mixing. Following the CMS searches~\cite{CMS:2024nca,CMS:2026vh}
we consider three dark-photon scenarios:
\textsc{dp} ($m_{A'}=0.5\GeV$, $A'\to ee:\mu\mu:\pi\pi = 40:40:20\%$),
\textsc{dph} ($m_{A'}=0.7\GeV$, $15:15:70\%$) and
\textsc{gen} ($m_{A'}=1\GeV$, $A'\to\pi\pi$ $100\%$).
We also use the same $(\mphi,\TD)$ grid as the CMS searches~\cite{CMS:2026vh}: $\mphi=1,2,\dots,8\GeV$ for
\textsc{dp}, $\mphi=1.4,2,\dots,8\GeV$ for \textsc{dph} and $\mphi=2,\dots,8\GeV$ for \textsc{gen}, so that $\mphi\ge2m_{A'}$. Each mass is combined with $\TD/\mphi=2^{k/2}$, $k=-4,\dots,4$,
i.e.\ $\TD/\mphi=0.25$--$4$ in steps of $\sqrt2$, with $\TD$ rounded to two decimals as in
Ref.~\cite{CMS:2026vh}. This gives 207 benchmark points.
For the points at the kinematic threshold, $\mphi=2m_{A'}$, the dark mesons and dark photons are given a width
of $1\,\text{MeV}$ in \textsc{Pythia}~8.3~\cite{Bierlich:2022pfr}. The average dark-meson multiplicity ranges from about 85 ($\mphi=1\GeV$,
$\TD=0.25\GeV$) to about 5 ($\mphi=\TD=8\GeV$), and is even lower for hotter showers. CMS notes that values $\TD/\mphi\le0.25$ are not expected to be realised in any
pseudo-conformal hidden sector~\cite{CMS:2024nca}. We nevertheless include the 23 benchmarks with
$\TD/\mphi=0.25$ for completeness and for the comparison with the CMS limits.

The shower is generated with an independent Python implementation of the algorithm of
Ref.~\cite{SUEPgenerator}. We compiled the official generator and compared both at seven
$(\mphi,\TD)$ points with $2\times10^4$ showers each. The mean
multiplicities agree within $0.04$ and the Kolmogorov--Smirnov distances of the momentum and
sphericity distributions are $\le0.012$, compatible with statistical fluctuations. The comparison is shown in
Appendix~\ref{app:shower}.

\section{Simulation}
\label{sec:sim}

To be consistent with the official FCC-ee samples, the $e^+e^-\to\ell^+\ell^-H$
hard process is generated with \textsc{Whizard}~3~\cite{Kilian:2007gr} using the steering files of
the winter2023 production~\cite{FCCconfig}, which include a Gaussian beam-energy spread of $0.185\%$ per
beam and initial-state radiation. The only modifications are that the Higgs boson is left undecayed and
that the events are written in the Les Houches format. The Higgs boson is then replaced by the SUEP shower. \textsc{Pythia}~8.3 performs the dark-meson and
dark-photon decays, final-state radiation and the decays of SM hadrons, with the luminous-region parameters and decay volume of
the official cards. The detector response is simulated with \textsc{Delphes}~\cite{deFavereau:2013fsa}
and the winter2023 IDEA card within Key4hep~\cite{Key4hep}. Charged particles are reconstructed for
$p_T>100\,\text{MeV}$ and $|\eta|<2.56$. We generate $2\times10^4$ events per benchmark and
lepton flavour. The signal is normalised to $\sigma(e^+e^-\to\ell^+\ell^-H)$ of the central samples,
$6.76\,\text{fb}$ ($\mu\mu$) and $7.16\,\text{fb}$ ($ee$), times $\BR(\Hsuep)$. The production process is the
SM one, so the expected number of signal events before the selection does not depend on the benchmark. It amounts
to $1.50\times10^5\,\BR(\Hsuep)$ in $10.8\abinv$, or 150 events for $\BR(\Hsuep)=10^{-3}$.

\begin{figure}[!htbp]
  \centering
  \IfFileExists{figures/signal_vs_ZH.png}{%
    \includegraphics[width=\textwidth]{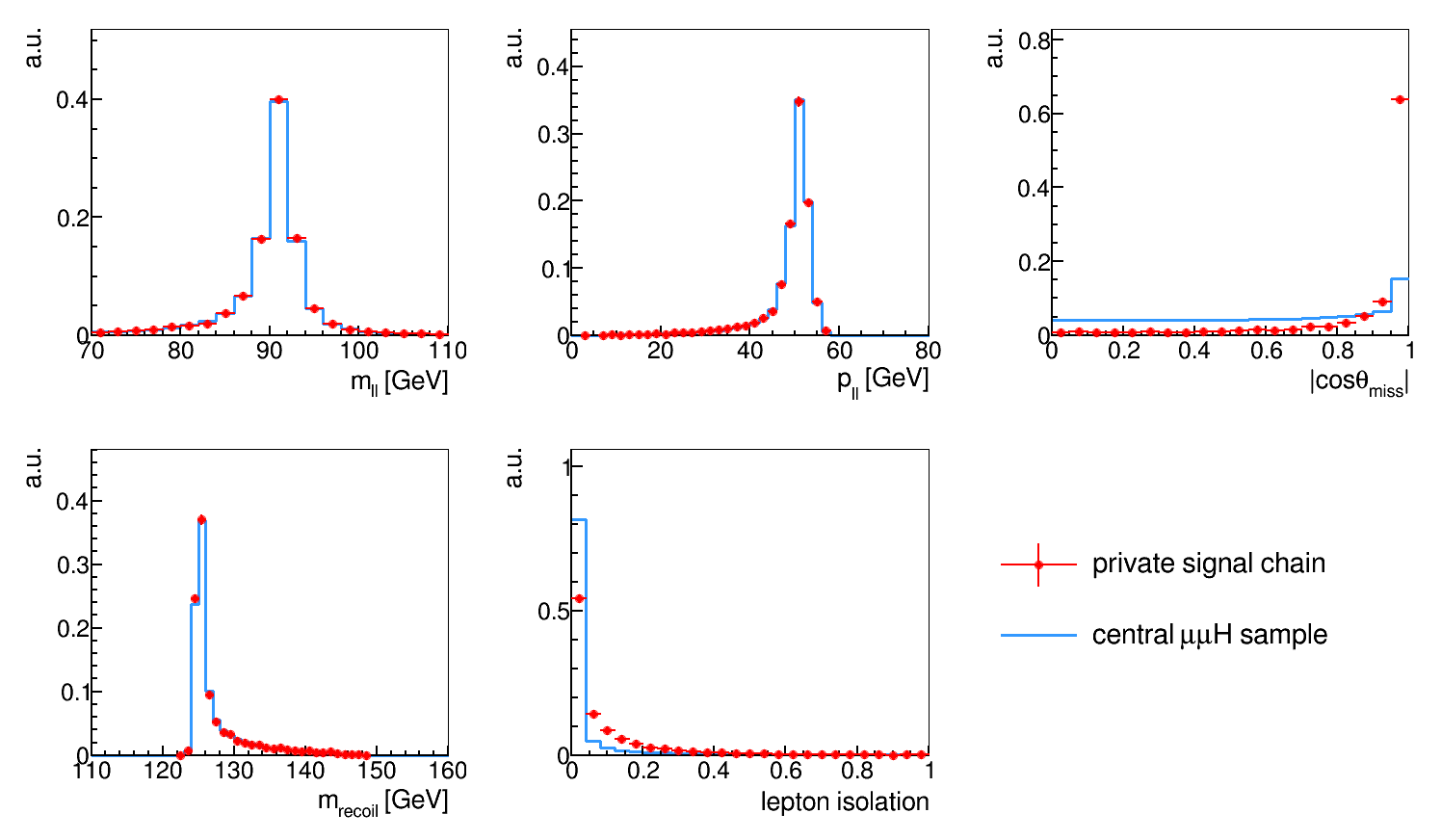}}{%
    \fbox{\parbox{0.8\textwidth}{\centering\todo{copy validation\_plots/signal\_vs\_ZH.png from lxplus}}}}
  \caption{Comparison of the private $\Hsuep$ signal ($\mphi=\TD=2\GeV$, \textsc{dp}, $Z\to\mu\mu$) with
    the central $e^+e^-\to\mu^+\mu^-H$ sample after the same $Z$ selection, normalised to unit area: dilepton
    mass, dilepton momentum, $|\cos\theta_\text{miss}|$, recoil mass (before any requirement on
    $\cos\theta_\text{miss}$) and relative isolation of the leptons. The $Z$-related distributions agree; the
    differences in $|\cos\theta_\text{miss}|$ (fully visible SUEP, missing momentum from initial-state
    radiation along the beam) and in the isolation (SUEP activity near the leptons) are physical.}
  \label{fig:validation}
\end{figure}

Since the $Z\to\ell^+\ell^-$ kinematics do not depend on the Higgs boson
decay, the private signal chain can be validated against the central $e^+e^-\to\mu^+\mu^-H$
sample. After the selection described in Sect.~\ref{sec:sel} is applied to both samples, the efficiencies of all
$Z$-related requirements agree within 1\%. The dilepton mass, dilepton momentum and recoil-mass
distributions shown in Fig.~\ref{fig:validation} agree with Kolmogorov--Smirnov probabilities of
0.79, 1.00 and 0.56, respectively. The mean recoil masses, including the initial-state-radiation tail,
are $127.25$ and $127.23\GeV$. A rare abort of the Delphes track-covariance smearing (about one event in
$10^5$, but up to about one in $10^3$ for the many soft tracks of the coldest and lightest showers) causes
the loss of the affected simulation job. Such jobs are regenerated with a different seed, and in smaller
jobs where needed. Since a failed job writes no output, this does not bias the normalisation.

All SM backgrounds are taken from the central winter2023 IDEA
production~\cite{FCCconfig} and are listed in Table~\ref{tab:bkg}. They comprise $ZH$ with inclusive
Higgs boson decays, $ZZ$, $WW$, $Z/\gamma^*\to\ell\ell$, $e\gamma\to eZ$ and $\gamma\gamma\to\ell\ell$. The
$ZH$ process is the dominant background after the full selection. The full statistics of all
samples are used.

\begin{table}[!htbp]
  \centering\small
  \caption{Background samples (winter2023, IDEA Delphes; the common suffix \texttt{\_ecm240} of the
    sample names is omitted) with cross sections, number of processed events and expected events in
    $10.8\abinv$. $^a$\,$30<m_{ee}<150\GeV$. $^b$\,Sum of the \texttt{egamma} and \texttt{gammae} samples.}
  \label{tab:bkg}
  \begin{tabular}{llrrr}
    \toprule
    Process & Sample & $\sigma$ [pb] & $N_\text{MC}$ [$10^6$] & $N_\text{exp}$ [$10^6$] \\
    \midrule
$e^+e^-\to\mu^+\mu^-H$ & \texttt{\footnotesize wzp6\_ee\_mumuH} & 0.006764 & 1.2 & 0.0731 \\
$e^+e^-\to e^+e^-H$ & \texttt{\footnotesize wzp6\_ee\_eeH} & 0.007161 & 1.2 & 0.0773 \\
$ZZ$ & \texttt{\footnotesize p8\_ee\_ZZ} & 1.359 & 56.2 & 14.7 \\
$WW\to\mu\nu\mu\nu$ & \texttt{\footnotesize p8\_ee\_WW\_mumu} & 0.2579 & 10.0 & 2.79 \\
$WW\to e\nu e\nu$ & \texttt{\footnotesize p8\_ee\_WW\_ee} & 0.2579 & 10.0 & 2.79 \\
$Z/\gamma^*\to\mu^+\mu^-$ & \texttt{\footnotesize wzp6\_ee\_mumu} & 5.288 & 53.4 & 57.1 \\
$Z/\gamma^*\to e^+e^-$\,$^a$ & \texttt{\footnotesize wzp6\_ee\_ee\_Mee\_30\_150} & 8.305 & 85.4 & 89.7 \\
$Z/\gamma^*\to\tau^+\tau^-$ & \texttt{\footnotesize wzp6\_ee\_tautau} & 4.668 & 52.4 & 50.4 \\
$e\gamma\to eZ(\mu\mu)$\,$^b$ & \texttt{\footnotesize wzp6\_egamma\_eZ\_Zmumu} & 0.2074 & 11.6 & 2.24 \\
$e\gamma\to eZ(ee)$\,$^b$ & \texttt{\footnotesize wzp6\_egamma\_eZ\_Zee} & 0.104 & 12.0 & 1.12 \\
$\gamma\gamma\to\mu^+\mu^-$ & \texttt{\footnotesize wzp6\_gaga\_mumu\_60} & 1.552 & 33.9 & 16.8 \\
$\gamma\gamma\to e^+e^-$ & \texttt{\footnotesize wzp6\_gaga\_ee\_60} & 0.873 & 22.5 & 9.43 \\
$\gamma\gamma\to\tau^+\tau^-$ & \texttt{\footnotesize wzp6\_gaga\_tautau\_60} & 0.836 & 33.7 & 9.03 \\
    \bottomrule
  \end{tabular}
\end{table}

\section{Event selection}
\label{sec:sel}

The preselection follows the official FCC-ee $ZH$ recoil analysis in FCCAnalyses~\cite{FCCAnalyses}.
Electrons or muons with $p>20\GeV$ are considered; at least one of them must be isolated (relative
isolation $<0.25$ in a cone $0.01<\Delta R<0.5$), and an opposite-charge pair must be present. Among
all such pairs, the $Z$ candidate minimises
$0.6\,(m_{\ell\ell}-91.2\GeV)^2+0.4\,(m_\text{rec}-125\GeV)^2$, where $m_\text{rec}$ is the mass
recoiling against the pair. We require $86<m_{\ell\ell}<96\GeV$, $20<p_{\ell\ell}<70\GeV$ and
$120<m_\text{rec}<140\GeV$.

The official analysis also requires $|\cos\theta_\text{miss}|<0.98$ to suppress
$Z/\gamma^*\to\ell\ell(\gamma)$ events with a photon lost in the beam pipe. As the SUEP final state is
fully visible, its missing momentum is dominated by initial-state radiation along the beam. As a result, this requirement would remove about half of the signal while keeping 90\% of the SM $ZH$ events. We
therefore do not apply it. The $Z/\gamma^*\to\ell\ell$ background is instead removed by the track
requirements described below.

\begin{figure}[!htbp]
  \centering
  \includegraphics[width=0.48\textwidth]{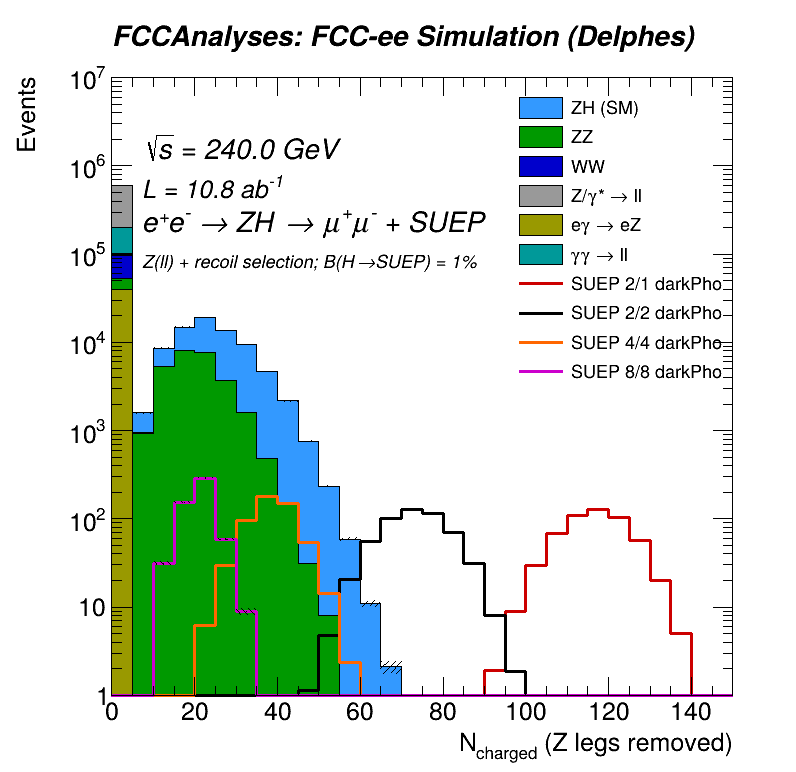}\hfill
  \includegraphics[width=0.48\textwidth]{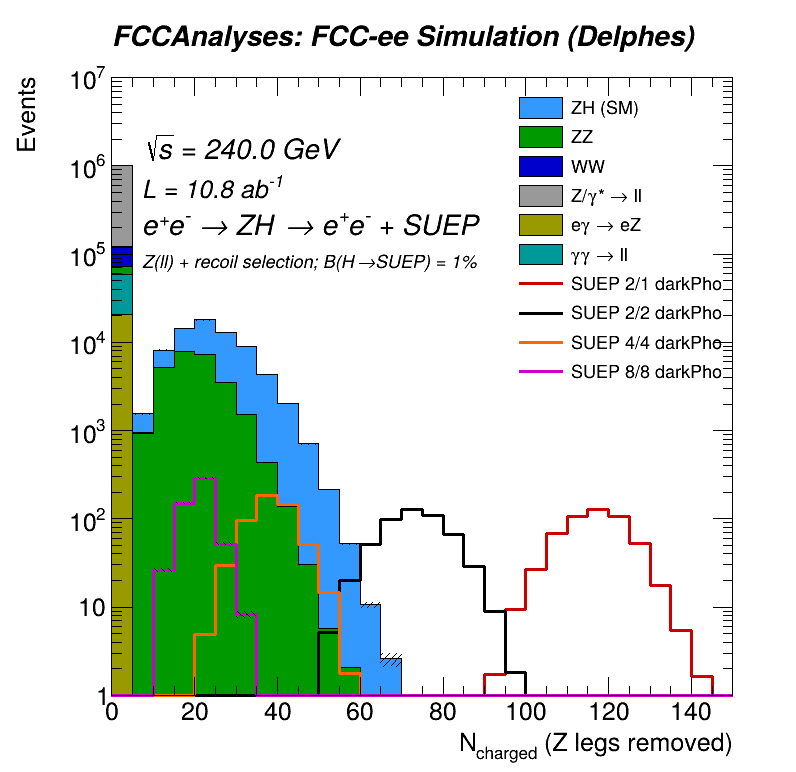}\\[1ex]
  \includegraphics[width=0.48\textwidth]{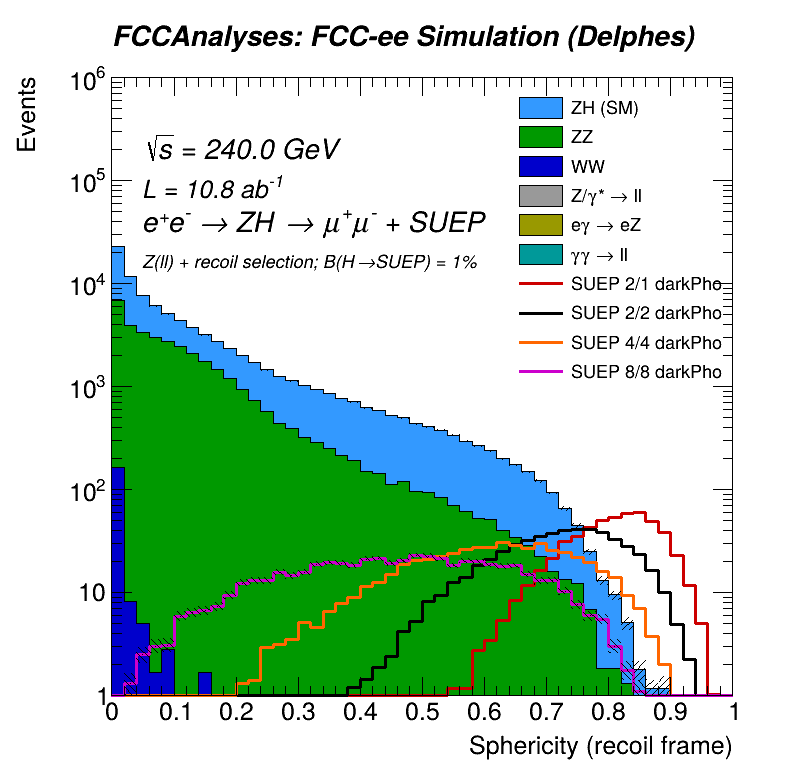}\hfill
  \includegraphics[width=0.48\textwidth]{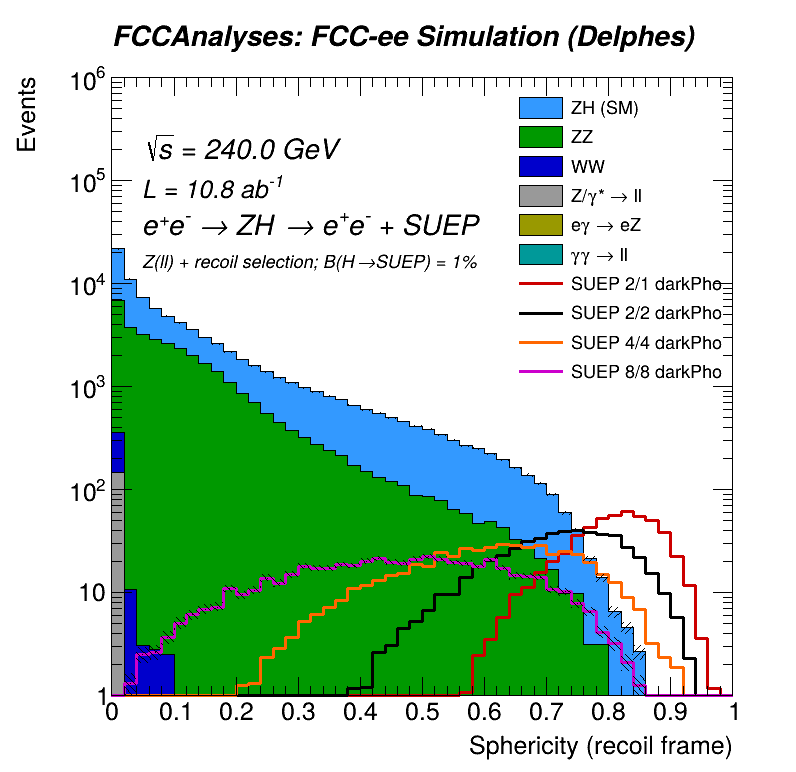}
  \caption{Charged-particle multiplicity (top) and sphericity in the Higgs boson rest frame (bottom)
    after the $Z(\ell\ell)$+recoil preselection, for $Z\to\mu\mu$ (left) and $Z\to ee$ (right).
    Backgrounds are stacked. The signals are shown for $\BR(\Hsuep)=1\%$ and the \textsc{dp} scenario
    ($m_{A'}=0.5\GeV$, $A'\to ee:\mu\mu:\pi\pi=40:40:20\%$); the legend entry ``SUEP $a/b$ darkPho''
    denotes $\mphi=a\GeV$ and $\TD=b\GeV$, i.e.\ $(\mphi,\TD)=(2,1)$, $(2,2)$, $(4,4)$ and $(8,8)\GeV$.}
  \label{fig:ntrk}
\end{figure}

\begin{figure}[!htbp]
  \centering
  \includegraphics[width=0.55\textwidth]{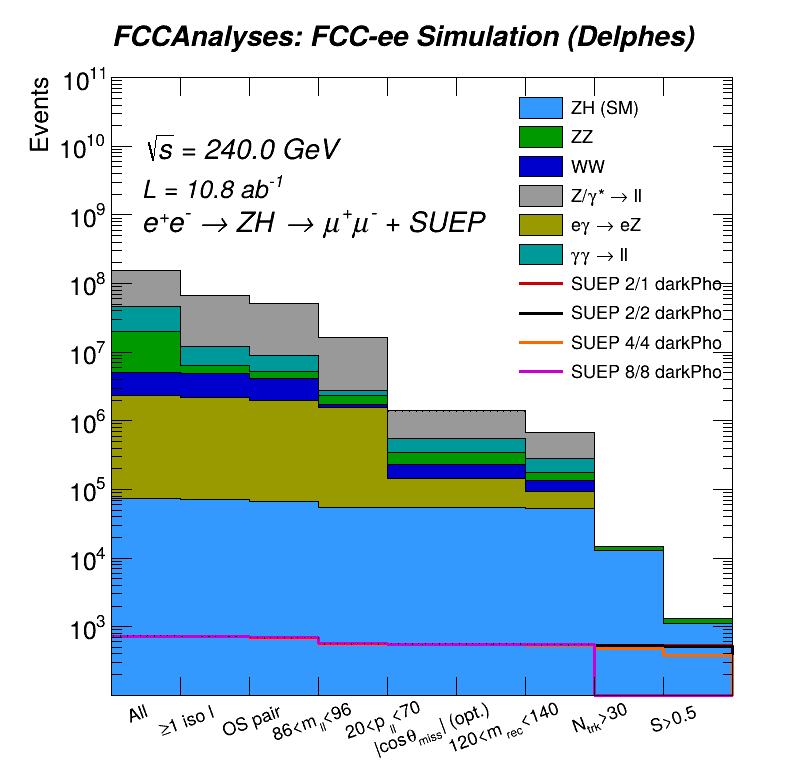}
  \caption{Event yields after each selection step for $Z\to\mu\mu$. The last two steps use the
    fixed illustrative requirements $\Ntrk>30$ and $S>0.5$; the limits use the requirements optimised
    per benchmark that are listed in Table~\ref{tab:limits}.}
  \label{fig:cutflow}
\end{figure}

The SUEP is characterised by the charged particles of the event excluding the two $Z$ leptons, which
in signal events are essentially the decay products of the Higgs boson. We use their multiplicity
$\Ntrk$ and their sphericity $S=\tfrac32(\lambda_2+\lambda_3)$, computed from the eigenvalues
$\lambda_1\ge\lambda_2\ge\lambda_3$ (with $\sum_k\lambda_k=1$) of the normalised momentum tensor
$S^{ab}=\sum_i p_i^ap_i^b/\sum_i|\vec p_i|^2$, $a,b=x,y,z$. Isotropic events have $S\to1$, whereas
back-to-back topologies such as $H\to b\bar b$ have $S\to0$. Since each dark meson yields up to four
charged particles through $\phi_D\to A'A'$ and $A'\to e^+e^-,\mu^+\mu^-,\pi^+\pi^-$, cold showers produce
far more tracks than SM Higgs boson decays. In contrast, $Z/\gamma^*\to\ell\ell$ and
$\gamma\gamma\to\ell\ell$ events have almost no tracks once the two leptons are removed. The sphericity is computed in the rest frame of
the recoil system, i.e.\ of the Higgs boson, since in the laboratory frame the Higgs boson momentum of
20--$70\GeV$ would elongate an isotropic shower along its flight direction. The boost is determined from the
two $Z$ leptons alone, $p_\text{rec}=(\sqrt{s},\vec 0)-p_{\ell\ell}$, and is therefore independent of the
soft tracks that are lost or poorly measured. Figure~\ref{fig:ntrk} shows both distributions after the preselection for four
representative benchmarks of the \textsc{dp} scenario, $(\mphi,\TD)=(2,1)$, $(2,2)$, $(4,4)$ and $(8,8)\GeV$, i.e.\
a cold shower with $\TD/\mphi=0.5$ and three showers with $\TD=\mphi$ and increasing dark-meson mass. For cold showers the signal populates $\Ntrk\gtrsim60$ and $S\gtrsim0.7$,
a region essentially free of SM background. For $\TD\gtrsim\mphi$ the dark mesons are few and
energetic, so the events become jet-like and overlap with the SM $ZH$ and $ZZ$ backgrounds.
Figure~\ref{fig:cutflow} shows the event yields after each selection step for fixed illustrative requirements.
Table~\ref{tab:mcstat} gives, for each background sample, the number of Monte Carlo (MC) events after the
preselection, the largest $\Ntrk$ in the full sample and the number of MC events above several $\Ntrk$ values.
Most samples retain between $10^4$ and $10^6$ MC events after the preselection. Nevertheless, the
$Z/\gamma^*\to\ell\ell$, $e\gamma\to eZ$ and $\gamma\gamma\to\ell\ell$ events contain at most one charged particle
besides the two leptons, and the $Z/\gamma^*\to\tau\tau$, $\gamma\gamma\to\tau\tau$ and $WW$ events at most 10. The
$\Ntrk$ requirements thus remove these processes for all but the hottest showers. Only the $ZH$ and $ZZ$ samples
contain events with $\Ntrk>30$.

\begin{table}[!htbp]
  \centering\small
  \caption{Number of Monte Carlo events of the background samples after the $Z(\ell\ell)$+recoil preselection in the
    $\mu\mu$ and $ee$ channels, largest $\Ntrk$ in the full sample and number of MC events above several $\Ntrk$
    values. No sample has an MC event with $\Ntrk>78$. The last column gives the upper estimate $1.14\,w$ in expected
    events for a channel without selected MC event, where $w$ is the number of expected events per MC event as
    defined in Sect.~\ref{sec:stat}.}
  \label{tab:mcstat}
  \begin{tabular}{llrrrrrrr}
    \toprule
    Process & & $N_\text{MC}$ & max. & \multicolumn{4}{c}{MC events with $\Ntrk>$} & $1.14\,w$ \\
    \cmidrule(lr){5-8}
    & & [$10^3$] & $\Ntrk$ & 30 & 40 & 50 & 60 & \\
    \midrule
$ZH$ & $\mu\mu$ & 873 & 74 & 214\,300 & 40\,133 & 3\,717 & 158 & 0.07 \\
 & $ee$ & 770 & 78 & 188\,318 & 35\,396 & 3\,168 & 147 & 0.07 \\
\addlinespace[2pt]
$ZZ$ & $\mu\mu$ & 159 & 61 & 6\,668 & 532 & 24 & 1 & 0.30 \\
 & $ee$ & 152 & 67 & 6\,242 & 496 & 26 & 1 & 0.30 \\
\addlinespace[2pt]
$WW\to\ell\nu\ell\nu$ & $\mu\mu$ & 158 & 10 & 0 & 0 & 0 & 0 & 0.32 \\
 & $ee$ & 166 & 10 & 0 & 0 & 0 & 0 & 0.32 \\
\addlinespace[2pt]
$Z/\gamma^*\to\ell\ell$ & $\mu\mu$ & 362 & 0 & 0 & 0 & 0 & 0 & 1.22 \\
 & $ee$ & 837 & 1 & 0 & 0 & 0 & 0 & 1.20 \\
\addlinespace[2pt]
$Z/\gamma^*\to\tau\tau$ & $\mu\mu$ & 14 & 0 & 0 & 0 & 0 & 0 & 1.10 \\
 & $ee$ & 15 & 4 & 0 & 0 & 0 & 0 & 1.10 \\
\addlinespace[2pt]
$e\gamma\to eZ$ & $\mu\mu$ & 206 & 1 & 0 & 0 & 0 & 0 & 0.44 \\
 & $ee$ & 224 & 1 & 0 & 0 & 0 & 0 & 0.21 \\
\addlinespace[2pt]
$\gamma\gamma\to\ell\ell$ & $\mu\mu$ & 201 & 0 & 0 & 0 & 0 & 0 & 0.56 \\
 & $ee$ & 91 & 0 & 0 & 0 & 0 & 0 & 0.48 \\
\addlinespace[2pt]
$\gamma\gamma\to\tau\tau$ & $\mu\mu$ & 0.4 & 0 & 0 & 0 & 0 & 0 & 0.31 \\
 & $ee$ & 0.3 & 2 & 0 & 0 & 0 & 0 & 0.31 \\
    \bottomrule
  \end{tabular}
\end{table}

\section{Statistical analysis}
\label{sec:stat}

For each benchmark we compute the median expected 95\% CL upper limit on $\BR(\Hsuep)$ in the
$\text{CL}_s$ formalism~\cite{Junk:1999kv,Read:2002hq} in two ways. In a counting experiment, we scan lower
thresholds on $\Ntrk$ and $S$ in the combined $\mu\mu+ee$ sample, choose the pair that minimises the expected
limit, and compute the limit with Poisson statistics for an observation equal to the rounded background
expectation $B$. Across the grid, the optimised selection retains between 12 and 71\% of the
$\ell\ell H$ signal events, with a median of 43\%. For $\BR(\Hsuep)=10^{-3}$ this corresponds to 18 to 107 signal
events. In a shape analysis, we use a binned likelihood over the full $(\Ntrk,S)$ plane after the
preselection, without any threshold, in $15\times10$ bins of width $\Delta\Ntrk=20$ and $\Delta S=0.1$ and with the two
lepton channels as separate bins, in the asymptotic approximation~\cite{Cowan:2010js}. If the optimal counting
experiment has $B\le200$ events, the bins populated by the signal contain only a few expected background events,
where the asymptotic approximation is not reliable, and we quote the counting result. This applies to 98 of the 207
benchmarks. If $B>200$, the selection cannot isolate the signal, the asymptotic approximation holds, and we quote
the shape result, which exploits the full distributions. In the low-background regime the asymptotic shape fit would
give limits lower by up to 30\% (median 12\%), so the quoted counting limits are conservative in this respect.
Both limits are computed with our own implementation of these standard methods. Systematic uncertainties are not included in the main results; their possible impact is discussed in
Sect.~\ref{sec:outlook}.

For the cold showers, with an average dark-meson multiplicity above 17, the optimised thresholds lie between
$\Ntrk>62$ and $\Ntrk>126$. As shown in Table~\ref{tab:mcstat}, only the $ZH$ and $ZZ$ samples have MC events in this
region, and none are left for the highest thresholds. For the hottest showers the $\Ntrk$ threshold can be as low as
8, and a few $WW$ events also pass the selection. We treat processes without selected MC event in two ways. In the
\emph{conservative} treatment, each such process contributes 1.14 times its number of expected events per MC event,
$w=N_\text{exp}/N_\text{MC}$. The factor 1.14 is the 68\% CL Poisson upper limit for zero observed events. This
estimate is dominated by the large $Z/\gamma^*\to\ell\ell$, $\tau\tau$ and $\gamma\gamma\to\ell\ell$ samples. These
processes never exceed $\Ntrk=10$ after the preselection, far below the thresholds for the cold showers. In the
\emph{physics-bounded} treatment, we therefore apply the upper estimate only to processes whose MC sample reaches at
least half of the $\Ntrk$ threshold. For the cold showers these are $ZZ$ and $ZH$, and for the hottest showers also
$WW$ and $\tau\tau$. For $ZH$ and $ZZ$ the upper estimate exceeds the expected tail. In the highest-$\Ntrk$ columns of
Table~\ref{tab:mcstat}, the number of MC events of both samples falls by about a factor of 20 per 10 tracks. An
exponential extrapolation of this fall-off gives about 0.15 expected $ZZ$ events per channel above $\Ntrk=62$ and 0.02
$ZH$ events above $\Ntrk=80$, whereas the upper estimates are 0.30 and 0.07. With the physics-bounded treatment, the
remaining background for the cold showers is 0.4 to 1.5 events of SM $ZH$ and $ZZ$, compared with 8 to 10 events in
the conservative treatment. Appendix~\ref{app:bkgsel} lists the background composition after the optimised
selection for representative benchmarks.

\section{Results}
\label{sec:results}

\begin{figure}[!htbp]
  \centering
  \includegraphics[width=0.85\textwidth]{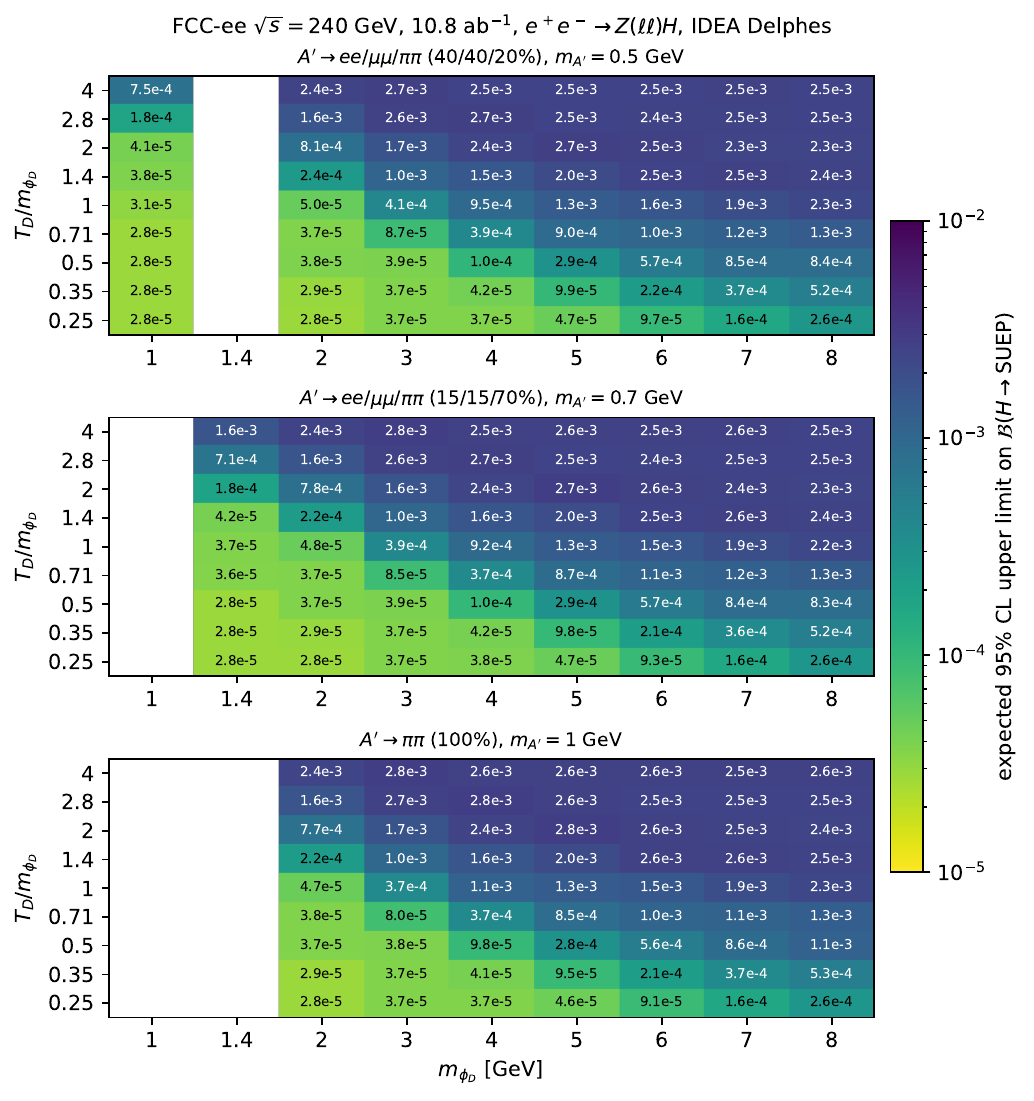}
  \caption{Expected 95\% CL upper limits on $\BR(\Hsuep)$ in the $(\mphi,\TD/\mphi)$ plane for the three
    dark-photon scenarios (physics-bounded background treatment).}
  \label{fig:map}
\end{figure}

The expected limits for representative benchmarks are listed in Table~\ref{tab:limits}, and those for
the full grid are shown in Fig.~\ref{fig:map}. Appendix~\ref{app:full} lists the limits for all 207 benchmarks
and shows the map for the conservative treatment. The sensitivity is
governed by the average dark-meson multiplicity $\langle N\rangle\simeq m_H/\langle E_\phi\rangle$ of
Sect.~\ref{sec:theory}. For the 46 benchmarks with $\langle N\rangle\gtrsim17$, i.e.\ cold showers of
light dark mesons, the selection retains 55--70\% of the $\ell\ell H$ events with at most 1.5 background
events, and the expected limit reaches $\BR(\Hsuep)\simeq(2.8$--$5.0)\times10^{-5}$ (physics-bounded) or
$(6.7$--$7.9)\times10^{-5}$ (conservative). For hotter showers or heavier dark mesons the multiplicity
decreases and the signal overlaps with SM Higgs boson decays to jets, so the sensitivity degrades to
$(1$--$3)\times10^{-3}$. In this regime, the binned $(\Ntrk,S)$ likelihood improves the cut-based result by a factor
of 1.2--2.3. The three dark-photon scenarios give nearly identical results (within 40\%), as the analysis
relies only on the charged-particle multiplicity and its isotropy and not on the identity of the
final-state particles.

\begin{table}[!htbp]
  \centering\small
  \caption{Expected 95\% CL upper limits on $\BR(\Hsuep)$ ($\mu\mu+ee$, $10.8\abinv$) for representative
    benchmarks: optimised requirements and signal efficiency $\epsilon$ relative to all $\ell\ell H$
    events, background $B$ and limits in the conservative and physics-bounded treatments
    defined in Sect.~\ref{sec:stat}; requirements, $\epsilon$ and $B$ refer to the physics-bounded treatment.
    C\&C: cut and count with Poisson $\text{CL}_s$; 2D: binned $(\Ntrk,S)$ likelihood.}
  \label{tab:limits}
  \begin{tabular}{ccccccrccc}
    \toprule
    $\mphi$ & $\TD$ & $A'$ & $\Ntrk$ & $S$ & $\epsilon$ & $B$ & conservative & physics-bounded & method \\
    $[\GeV]$ & $[\GeV]$ & & & & & & & & \\
    \midrule
1 & 0.25 & \textsc{dp} & $>126$ & $>0.00$ & 0.71 & 0.44 & $6.8\times10^{-5}$ & $2.8\times10^{-5}$ & C\&C \\
1.4 & 0.35 & \textsc{dph} & $>126$ & $>0.00$ & 0.71 & 0.44 & $6.8\times10^{-5}$ & $2.8\times10^{-5}$ & C\&C \\
2 & 0.5 & \textsc{dp} & $>126$ & $>0.00$ & 0.71 & 0.44 & $6.8\times10^{-5}$ & $2.8\times10^{-5}$ & C\&C \\
2 & 1 & \textsc{dp} & $>68$ & $>0.30$ & 0.70 & 1.5 & $6.9\times10^{-5}$ & $3.8\times10^{-5}$ & C\&C \\
2 & 2 & \textsc{dp} & $>68$ & $>0.30$ & 0.53 & 1.5 & $8.8\times10^{-5}$ & $5.0\times10^{-5}$ & C\&C \\
2 & 2 & \textsc{dph} & $>68$ & $>0.30$ & 0.54 & 1.5 & $8.7\times10^{-5}$ & $4.8\times10^{-5}$ & C\&C \\
3 & 3 & \textsc{gen} & $>50$ & $>0.66$ & 0.24 & 36.2 & $4.0\times10^{-4}$ & $3.7\times10^{-4}$ & C\&C \\
4 & 2 & \textsc{dp} & $>58$ & $>0.69$ & 0.36 & 4.5 & $1.4\times10^{-4}$ & $1.0\times10^{-4}$ & C\&C \\
4 & 4 & \textsc{dp} & $>34$ & $>0.64$ & 0.26 & 536 & $9.4\times10^{-4}$ & $9.5\times10^{-4}$ & 2D \\
8 & 2 & \textsc{dp} & $>40$ & $>0.78$ & 0.26 & 18.4 & $2.9\times10^{-4}$ & $2.6\times10^{-4}$ & C\&C \\
8 & 8 & \textsc{dp} & $>12$ & $>0.43$ & 0.40 & 8\,224 & $2.2\times10^{-3}$ & $2.3\times10^{-3}$ & 2D \\
8 & 32 & \textsc{gen} & $>10$ & $>0.12$ & 0.51 & 52\,942 & $2.6\times10^{-3}$ & $2.6\times10^{-3}$ & 2D \\
    \bottomrule
  \end{tabular}
\end{table}

The CMS searches in $VH$~\cite{CMS:2026vh} and gluon-fusion~\cite{CMS:2024nca}
production use the same signal model, dark-photon scenarios and $(\mphi,\TD)$ grid. Their expected limits
on $\sigma\BR(\Hsuep)/\sigma_\text{SM}$ are available in HEPData~\cite{CMS:2026vh}. For SM Higgs boson
production, these are limits on $\BR(\Hsuep)$. Table~\ref{tab:lhc} and Fig.~\ref{fig:contours} compare them with our expected
limits, and Fig.~\ref{fig:lhc_curves} in Appendix~\ref{app:full} shows both as a function of $\TD/\mphi$. The CMS searches are most sensitive to the
coldest showers of the lightest dark mesons, where the gluon-fusion search reaches
$\BR(\Hsuep)\approx(6$--$8)\times10^{-4}$ for $\mphi\le1.4\GeV$ and $\TD/\mphi\le0.5$. Their expected limits are
below $0.01$ for only 16 of the 207 benchmarks and exceed unity for 133 of them. The FCC-ee expected limits are better
by a factor of 9--30 at the most favourable CMS points, by at least a factor of 40 for $\mphi\ge2\GeV$, and by two
to six orders of magnitude for $\TD\ge\mphi$. The best ATLAS limit, $\BR(\Hsuep)\approx2\times10^{-3}$, is
obtained for a different benchmark choice~\cite{ATLAS:2026suep}. HL-LHC projections for these benchmarks are not yet available, so a comparison with them is left
for future work.

\begin{table}[!htbp]
  \centering\small
  \caption{Expected 95\% CL upper limits on $\BR(\Hsuep)$: FCC-ee ($\mu\mu+ee$, $10.8\abinv$; conservative and
    physics-bounded) and CMS with $138\,\text{fb}^{-1}$ ($VH$~\cite{CMS:2026vh} and gluon fusion~\cite{CMS:2024nca},
    expected, from HEPData), and the improvement factor of the FCC-ee over the better CMS expected limit.}
  \label{tab:lhc}
  \setlength{\tabcolsep}{4pt}\footnotesize
  \begin{tabular}{cccccccc}
    \toprule
    $\mphi$ & $\TD$ & $A'$ & \multicolumn{2}{c}{FCC-ee} & \multicolumn{2}{c}{CMS (expected)} & improvement \\
    $[\GeV]$ & $[\GeV]$ & & conservative & physics-bounded & $VH$ & ggF & factor \\
    \midrule
1 & 0.25 & \textsc{dp} & $6.8\times10^{-5}$ & $2.8\times10^{-5}$ & $1.7\times10^{-2}$ & $6.7\times10^{-4}$ & $9.9$--$24$ \\
1.4 & 0.35 & \textsc{dph} & $6.8\times10^{-5}$ & $2.8\times10^{-5}$ & $4.4\times10^{-3}$ & $6.1\times10^{-4}$ & $9$--$22$ \\
2 & 0.5 & \textsc{dp} & $6.8\times10^{-5}$ & $2.8\times10^{-5}$ & $7.3\times10^{-3}$ & $4.6\times10^{-3}$ & $68$--$160$ \\
2 & 1 & \textsc{dp} & $6.9\times10^{-5}$ & $3.8\times10^{-5}$ & $1.9\times10^{-2}$ & $5.1\times10^{-2}$ & $280$--$510$ \\
2 & 2 & \textsc{dp} & $8.8\times10^{-5}$ & $5.0\times10^{-5}$ & $1.5\times10^{-1}$ & $4.8\times10^{0}$ & $1.8\times10^{3}$--$3.1\times10^{3}$ \\
2 & 2 & \textsc{dph} & $8.7\times10^{-5}$ & $4.8\times10^{-5}$ & $8.9\times10^{-2}$ & $5.7\times10^{0}$ & $1.0\times10^{3}$--$1.8\times10^{3}$ \\
3 & 3 & \textsc{gen} & $4.0\times10^{-4}$ & $3.7\times10^{-4}$ & $6.1\times10^{-1}$ & $4.0\times10^{1}$ & $1.5\times10^{3}$--$1.6\times10^{3}$ \\
4 & 2 & \textsc{dp} & $1.4\times10^{-4}$ & $1.0\times10^{-4}$ & $3.4\times10^{-1}$ & $1.8\times10^{1}$ & $2.4\times10^{3}$--$3.2\times10^{3}$ \\
4 & 4 & \textsc{dp} & $9.4\times10^{-4}$ & $9.5\times10^{-4}$ & $9.5\times10^{0}$ & $4.4\times10^{2}$ & $1.0\times10^{4}$--$1.0\times10^{4}$ \\
8 & 2 & \textsc{dp} & $2.9\times10^{-4}$ & $2.6\times10^{-4}$ & $2.5\times10^{0}$ & $1.0\times10^{2}$ & $8.4\times10^{3}$--$9.6\times10^{3}$ \\
8 & 8 & \textsc{dp} & $2.2\times10^{-3}$ & $2.3\times10^{-3}$ & $2.2\times10^{2}$ & $2.7\times10^{2}$ & $9.6\times10^{4}$--$9.6\times10^{4}$ \\
    \bottomrule
  \end{tabular}
\end{table}

\begin{figure}[!htbp]
  \centering
  \includegraphics[width=\textwidth]{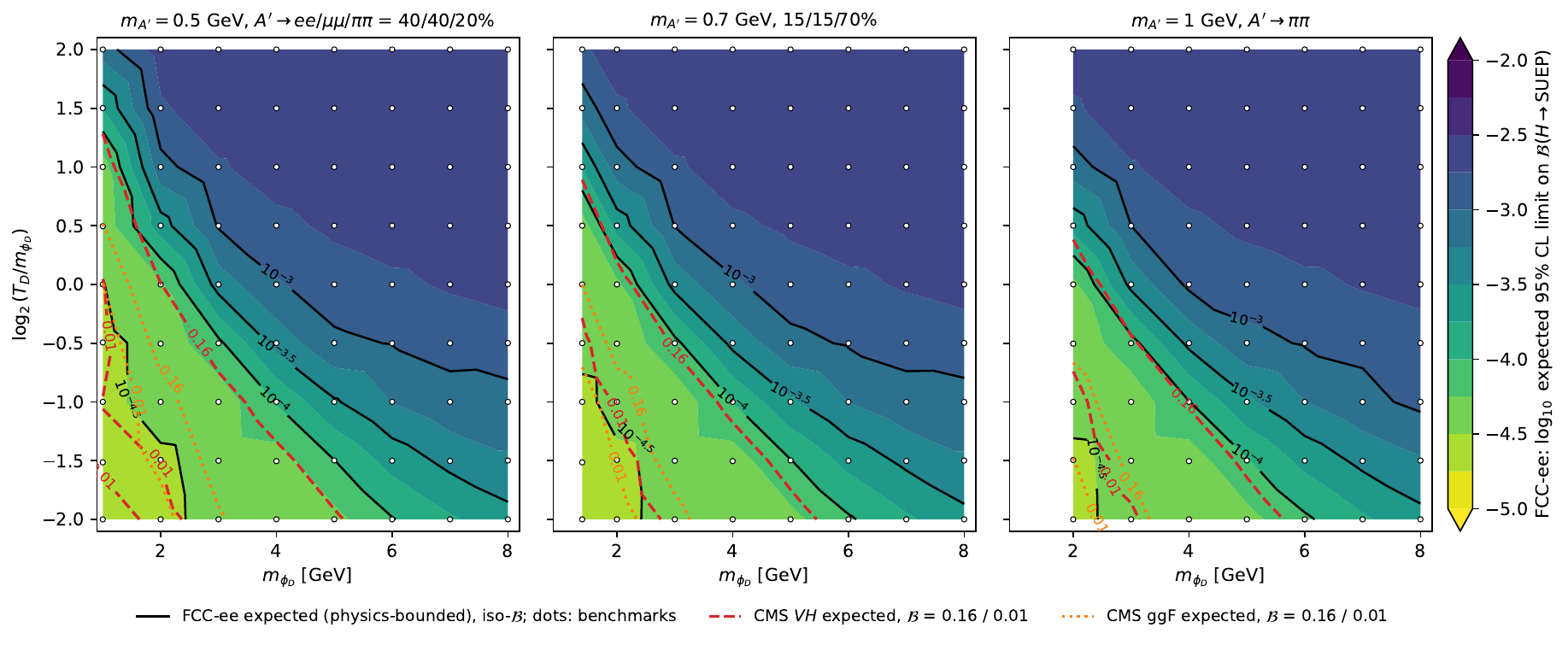}
  \caption{FCC-ee expected 95\% CL upper limits on $\BR(\Hsuep)$ (colour, physics-bounded treatment) in the
    $(\mphi,\log_2(\TD/\mphi))$ plane, linearly interpolated between the benchmark points (dots), with contours of
    constant $\BR$ (solid). The dashed and dotted lines show where the expected CMS limits in $VH$~\cite{CMS:2026vh}
    and gluon-fusion~\cite{CMS:2024nca} production reach $\BR(\Hsuep)=0.16$ (the CMS limit on undetected Higgs boson
    decays) and $0.01$; the CMS searches are not sensitive to the region above and to the right of these lines.}
  \label{fig:contours}
\end{figure}

\FloatBarrier  
\section{Discussion and outlook}
\label{sec:outlook}

The main results do not include systematic uncertainties. To illustrate their impact we assign a 10\%
uncertainty to the total background, added in quadrature to its statistical uncertainty in the cut-and-count
limit, and re-optimise the selection. For the nearly background-free
benchmarks with $\langle N\rangle\gtrsim17$ the limits are unchanged, and for $\TD/\mphi\le0.5$ they change by at
most 50\%. For hotter showers, where the signal overlaps with SM Higgs boson decays, the limits degrade by
factors of up to 3.6 at $\TD=\mphi$, up to about 23 at $\TD=2\mphi$ and up to about 31 at $\TD=4\mphi$, reaching at most
$\BR(\Hsuep)\approx8\times10^{-2}$. Even this weakest limit is several orders of magnitude below the expected CMS
limits for the same benchmarks. This treatment is conservative. The normalisation of the dominant SM $ZH$ background
will be measured at the per-mille level at the FCC-ee, and its shape in the $(\Ntrk,S)$ plane can be
constrained in signal-depleted regions. A binned likelihood fit with nuisance parameters would thus recover much of the degradation. For the
nearly background-free benchmarks the limit is driven by the signal efficiency, so the main uncertainties are
expected to come from the modelling of the dark shower and of low-momentum tracking. Charged particles below $p_T=100\,\text{MeV}$ are not
reconstructed in the IDEA Delphes card, which affects the coldest showers most. A study with the full
IDEA or CLD simulation would quantify the resulting loss of efficiency.

Only $Z\to\ell\ell$ decays (6.7\% of $Z$ decays) were used. The $Z\to\nu\bar\nu$ (20\%) and
$Z\to q\bar q$ (70\%) channels and the run at $\sqrt{s}=365\GeV$ offer substantial further reach. In
addition, SUEPs with the $Z$ boson as portal could be searched for at the $Z$ pole. These extensions are
left for future work.

\section{Conclusions}
\label{sec:conclusions}

We have studied Higgs boson decays to soft unclustered energy patterns at the
FCC-ee. Using the official FCC-ee simulation and analysis chain, the $Z\to\ell\ell$ recoil tag and the
charged-particle multiplicity and sphericity in the Higgs boson rest frame, we obtain expected 95\% CL
limits over the full 207-point grid of the CMS searches. They reach $\BR(\Hsuep)\simeq3\times10^{-5}$
for cold dark showers, where the search is nearly background free, and $(1$--$3)\times10^{-3}$ for hot
ones. For the same signal models, these limits are at least a factor of 9 better than the expected CMS limits for the lightest and
coldest showers, at least a factor of 40 better for $\mphi\ge2\GeV$, and two to six orders of magnitude
better for $\TD\ge\mphi$, where the LHC searches have almost no sensitivity. SUEPs are therefore a well-motivated target for
exotic Higgs boson decays at future $e^+e^-$ colliders.

\section*{Acknowledgements}
{\emergencystretch=1.5em  
This work was supported by the Turkish Energy, Nuclear and Mineral Research Agency (TENMAK) under Grant
No.~2025TENMAK(CERN)\allowbreak A5.H3.F2-05. We thank CERN for the computing resources used in this work, in particular the lxplus interactive service,
the HTCondor batch system and the EOS storage. We also thank the FCC-PED software and computing teams for the Key4hep and FCCAnalyses software and for the centrally produced FCC-ee winter2023 samples.
We are grateful to the members of the FCC BSM Working Group for valuable discussions and comments.\par}

\section*{Data and code availability}
The generation and analysis code and the data underlying the results of this study are available from the
authors upon reasonable request.

\clearpage
\FloatBarrier
\appendix
\section{Validation of the shower generator}
\label{app:shower}

\begin{figure}[!htbp]
  \centering
  \includegraphics[width=0.85\textwidth]{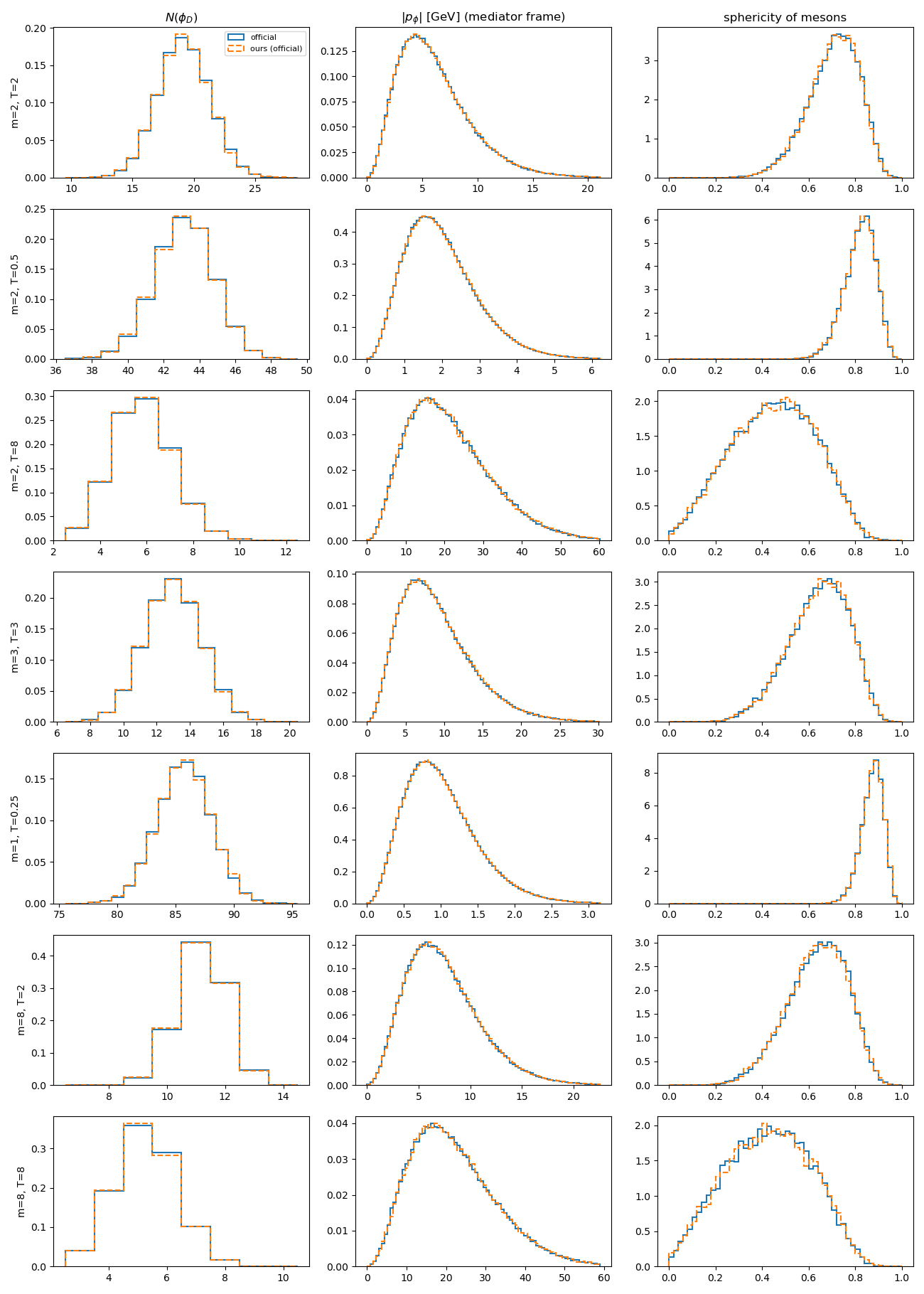}
  \caption{Dark-meson multiplicity, momentum in the Higgs boson rest frame and meson-level sphericity
    from our implementation (dashed) and the official SUEP generator~\cite{SUEPgenerator} (solid) for
    seven $(\mphi,\TD)$ points, $2\times10^4$ showers each.}
  \label{fig:shower}
\end{figure}

\clearpage
\section{Background composition after the selection}
\label{app:bkgsel}

\begin{table}[!htbp]
  \centering\footnotesize\setlength{\tabcolsep}{3pt}
  \caption{Expected background events after the optimised selection for the representative benchmarks of
    Table~\ref{tab:limits}, for $\mu\mu+ee$, $10.8\abinv$ and the physics-bounded treatment. For
    groups with selected MC events, the entry gives the expected events with the MC statistical uncertainty
    $w\sqrt{n}$ and, in parentheses, the number $n$ of selected MC events. For groups without selected MC event, the
    entry gives the upper estimate $1.14\,w$ defined in Sect.~\ref{sec:stat}, marked with ``$<$''. An
    asterisk marks a value that contains this upper estimate for one lepton channel. A zero means that no MC event is
    selected and that no upper estimate is applied, because the full MC sample stays far below the $\Ntrk$ threshold,
    as shown in Table~\ref{tab:mcstat}. ``Other'' comprises $Z/\gamma^*\to\ell\ell,\tau\tau$,
    $e\gamma\to eZ$ and $\gamma\gamma\to\ell\ell,\tau\tau$. $B$ is the total background, and $B_\text{cons}$ the total
    background of the conservative treatment with its own optimised selection.}
  \label{tab:bkgsel}
  \begin{tabular}{cccrrrrrr}
    \toprule
    $\mphi$ & $\TD$ & $A'$ & $ZH$ & $ZZ$ & $WW$ & Other & $B$ & $B_\text{cons}$ \\
    $[\GeV]$ & $[\GeV]$ & & & & & & & \\
    \midrule
1 & 0.25 & \textsc{dp} & $<$0.14 & $<$0.30 & 0 & 0 & 0.44 & 8.5 \\
1.4 & 0.35 & \textsc{dph} & $<$0.14 & $<$0.30 & 0 & 0 & 0.44 & 8.5 \\
2 & 0.5 & \textsc{dp} & $<$0.14 & $<$0.30 & 0 & 0 & 0.44 & 8.5 \\
2 & 1 & \textsc{dp} & 0.88\,$\pm$\,0.24 (14) & $<$0.60 & 0 & 0 & 1.5 & 8.5 \\
2 & 2 & \textsc{dp} & 0.88\,$\pm$\,0.24 (14) & $<$0.60 & 0 & 0 & 1.5 & 10.4 \\
2 & 2 & \textsc{dph} & 0.88\,$\pm$\,0.24 (14) & $<$0.60 & 0 & 0 & 1.5 & 10.4 \\
3 & 3 & \textsc{gen} & 35.1\,$\pm$\,1.5 (562) & 1.0\,$\pm$\,0.52 (4) & 0 & 0 & 36.2 & 53.5 \\
4 & 2 & \textsc{dp} & 3.9\,$\pm$\,0.49 (62) & $<$0.60 & 0 & 0 & 4.5 & 16.3 \\
4 & 4 & \textsc{dp} & 478\,$\pm$\,5.5 (7\,642) & 57.5\,$\pm$\,3.9 (220) & 0 & 0 & 536 & 607 \\
8 & 2 & \textsc{dp} & 17.1\,$\pm$\,1.0 (273) & 1.3\,$\pm$\,0.58 (5) & 0 & 0 & 18.4 & 31.3 \\
8 & 8 & \textsc{dp} & 6\,496\,$\pm$\,20 (103\,862) & 1\,727\,$\pm$\,21 (6\,608) & $<$0.64 & 0 & 8\,224 & 8\,231 \\
8 & 32 & \textsc{gen} & 31\,927\,$\pm$\,45 (510\,417) & 21\,013\,$\pm$\,74 (80\,406) & 0.60\,$\pm$\,0.28$^*$ (1) & $<$1.1 & 52\,942 & 52\,948 \\
    \bottomrule
  \end{tabular}
\end{table}

\clearpage
\section{Expected limits for all benchmarks}
\label{app:full}

\begin{figure}[!htbp]
  \centering
  \includegraphics[width=0.85\textwidth]{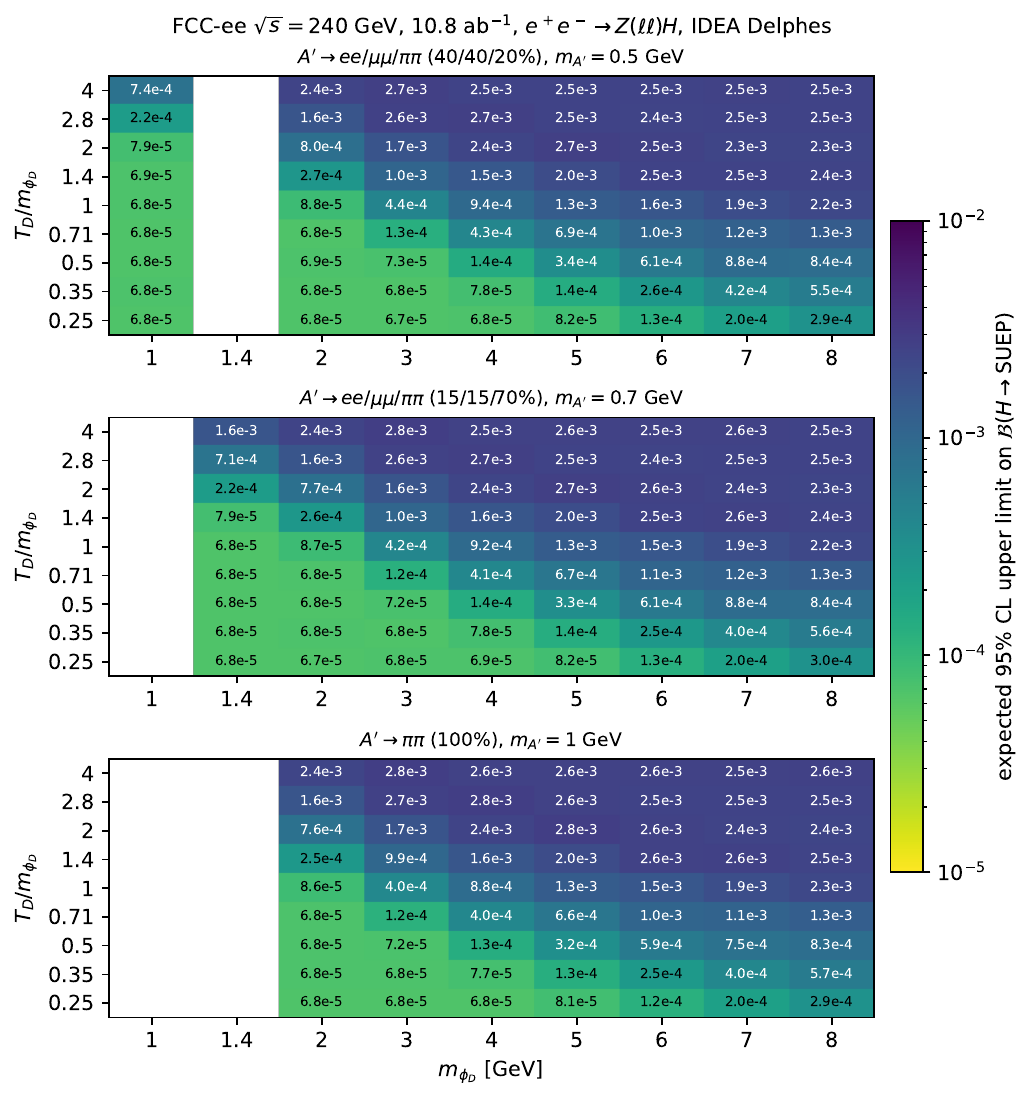}
  \caption{As Fig.~\ref{fig:map}, for the conservative background treatment.}
  \label{fig:map_cons}
\end{figure}

\begin{figure}[!htbp]
  \centering
  \includegraphics[width=\textwidth]{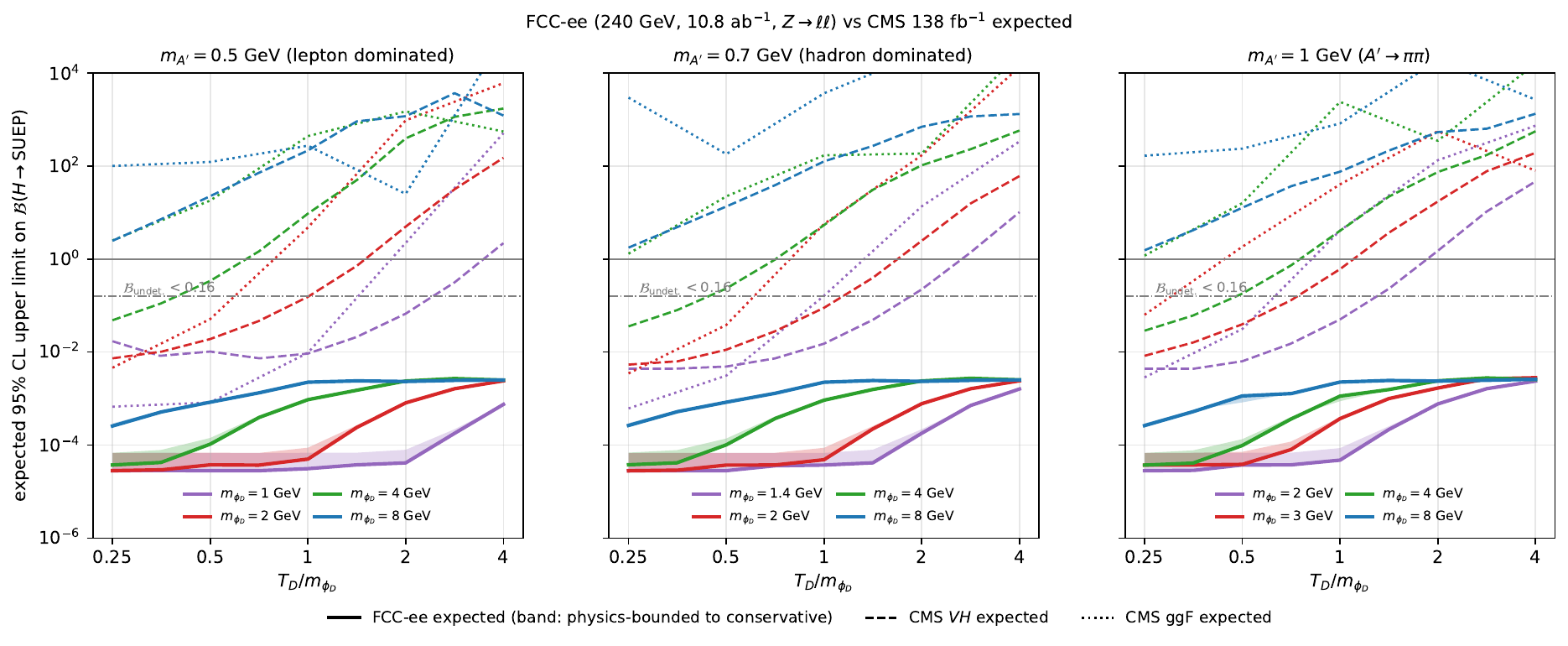}
  \caption{Expected 95\% CL upper limits on $\BR(\Hsuep)$ as a function of $\TD/\mphi$: FCC-ee (solid line:
    physics-bounded; band: up to the conservative treatment) and CMS expected limits in $VH$ (dashed) and gluon
    fusion (dotted) for the same benchmarks, shown for the lightest dark-meson mass of each scenario and three
    heavier ones.}
  \label{fig:lhc_curves}
\end{figure}

\FloatBarrier
\begin{longtable}{ccccccc}
  \caption{Expected 95\% CL upper limits on $\BR(\Hsuep)$ for all benchmarks: conservative and physics-bounded
    background treatments without systematic uncertainties, and physics-bounded with the 10\% background
    uncertainty discussed in Sect.~\ref{sec:outlook}.}\label{tab:full}\\
  \toprule
  $A'$ & $\mphi$ [GeV] & $\TD$ [GeV] & $\TD/\mphi$ & conservative & physics-bounded & 10\% bkg.\ syst. \\
  \midrule
  \endfirsthead
  \toprule
  $A'$ & $\mphi$ [GeV] & $\TD$ [GeV] & $\TD/\mphi$ & conservative & physics-bounded & 10\% bkg.\ syst. \\
  \midrule
  \endhead
  \bottomrule
  \endfoot
\textsc{dp} & 1 & 0.25 & 0.25 & $6.8\times10^{-5}$ & $2.8\times10^{-5}$ & $2.8\times10^{-5}$ \\
\textsc{dp} & 1 & 0.35 & 0.35 & $6.8\times10^{-5}$ & $2.8\times10^{-5}$ & $2.8\times10^{-5}$ \\
\textsc{dp} & 1 & 0.5 & 0.5 & $6.8\times10^{-5}$ & $2.8\times10^{-5}$ & $2.8\times10^{-5}$ \\
\textsc{dp} & 1 & 0.71 & 0.71 & $6.8\times10^{-5}$ & $2.8\times10^{-5}$ & $2.8\times10^{-5}$ \\
\textsc{dp} & 1 & 1 & 1 & $6.8\times10^{-5}$ & $3.1\times10^{-5}$ & $3.1\times10^{-5}$ \\
\textsc{dp} & 1 & 1.41 & 1.4 & $6.9\times10^{-5}$ & $3.8\times10^{-5}$ & $3.8\times10^{-5}$ \\
\textsc{dp} & 1 & 2 & 2 & $7.9\times10^{-5}$ & $4.1\times10^{-5}$ & $4.1\times10^{-5}$ \\
\textsc{dp} & 1 & 2.83 & 2.8 & $2.2\times10^{-4}$ & $1.8\times10^{-4}$ & $1.8\times10^{-4}$ \\
\textsc{dp} & 1 & 4 & 4 & $7.4\times10^{-4}$ & $7.5\times10^{-4}$ & $1.1\times10^{-3}$ \\
\textsc{dp} & 2 & 0.5 & 0.25 & $6.8\times10^{-5}$ & $2.8\times10^{-5}$ & $2.8\times10^{-5}$ \\
\textsc{dp} & 2 & 0.71 & 0.35 & $6.8\times10^{-5}$ & $2.9\times10^{-5}$ & $2.9\times10^{-5}$ \\
\textsc{dp} & 2 & 1 & 0.5 & $6.9\times10^{-5}$ & $3.8\times10^{-5}$ & $3.8\times10^{-5}$ \\
\textsc{dp} & 2 & 1.41 & 0.7 & $6.8\times10^{-5}$ & $3.7\times10^{-5}$ & $3.7\times10^{-5}$ \\
\textsc{dp} & 2 & 2 & 1 & $8.8\times10^{-5}$ & $5.0\times10^{-5}$ & $5.0\times10^{-5}$ \\
\textsc{dp} & 2 & 2.83 & 1.4 & $2.7\times10^{-4}$ & $2.4\times10^{-4}$ & $2.4\times10^{-4}$ \\
\textsc{dp} & 2 & 4 & 2 & $8.0\times10^{-4}$ & $8.1\times10^{-4}$ & $1.2\times10^{-3}$ \\
\textsc{dp} & 2 & 5.66 & 2.8 & $1.6\times10^{-3}$ & $1.6\times10^{-3}$ & $3.7\times10^{-3}$ \\
\textsc{dp} & 2 & 8 & 4 & $2.4\times10^{-3}$ & $2.4\times10^{-3}$ & $8.4\times10^{-3}$ \\
\textsc{dp} & 3 & 0.75 & 0.25 & $6.7\times10^{-5}$ & $3.7\times10^{-5}$ & $3.7\times10^{-5}$ \\
\textsc{dp} & 3 & 1.06 & 0.35 & $6.8\times10^{-5}$ & $3.7\times10^{-5}$ & $3.7\times10^{-5}$ \\
\textsc{dp} & 3 & 1.5 & 0.5 & $7.3\times10^{-5}$ & $3.9\times10^{-5}$ & $3.9\times10^{-5}$ \\
\textsc{dp} & 3 & 2.12 & 0.71 & $1.3\times10^{-4}$ & $8.7\times10^{-5}$ & $8.7\times10^{-5}$ \\
\textsc{dp} & 3 & 3 & 1 & $4.4\times10^{-4}$ & $4.1\times10^{-4}$ & $4.1\times10^{-4}$ \\
\textsc{dp} & 3 & 4.24 & 1.4 & $1.0\times10^{-3}$ & $1.0\times10^{-3}$ & $1.6\times10^{-3}$ \\
\textsc{dp} & 3 & 6 & 2 & $1.7\times10^{-3}$ & $1.7\times10^{-3}$ & $4.1\times10^{-3}$ \\
\textsc{dp} & 3 & 8.49 & 2.8 & $2.6\times10^{-3}$ & $2.6\times10^{-3}$ & $1.1\times10^{-2}$ \\
\textsc{dp} & 3 & 12 & 4 & $2.7\times10^{-3}$ & $2.7\times10^{-3}$ & $3.0\times10^{-2}$ \\
\textsc{dp} & 4 & 1 & 0.25 & $6.8\times10^{-5}$ & $3.7\times10^{-5}$ & $3.7\times10^{-5}$ \\
\textsc{dp} & 4 & 1.41 & 0.35 & $7.8\times10^{-5}$ & $4.2\times10^{-5}$ & $4.2\times10^{-5}$ \\
\textsc{dp} & 4 & 2 & 0.5 & $1.4\times10^{-4}$ & $1.0\times10^{-4}$ & $1.0\times10^{-4}$ \\
\textsc{dp} & 4 & 2.83 & 0.71 & $4.3\times10^{-4}$ & $3.9\times10^{-4}$ & $3.9\times10^{-4}$ \\
\textsc{dp} & 4 & 4 & 1 & $9.4\times10^{-4}$ & $9.5\times10^{-4}$ & $1.4\times10^{-3}$ \\
\textsc{dp} & 4 & 5.66 & 1.4 & $1.5\times10^{-3}$ & $1.5\times10^{-3}$ & $3.5\times10^{-3}$ \\
\textsc{dp} & 4 & 8 & 2 & $2.4\times10^{-3}$ & $2.4\times10^{-3}$ & $8.2\times10^{-3}$ \\
\textsc{dp} & 4 & 11.31 & 2.8 & $2.7\times10^{-3}$ & $2.7\times10^{-3}$ & $2.4\times10^{-2}$ \\
\textsc{dp} & 4 & 16 & 4 & $2.5\times10^{-3}$ & $2.5\times10^{-3}$ & $5.7\times10^{-2}$ \\
\textsc{dp} & 5 & 1.25 & 0.25 & $8.2\times10^{-5}$ & $4.7\times10^{-5}$ & $4.7\times10^{-5}$ \\
\textsc{dp} & 5 & 1.77 & 0.35 & $1.4\times10^{-4}$ & $9.9\times10^{-5}$ & $9.9\times10^{-5}$ \\
\textsc{dp} & 5 & 2.5 & 0.5 & $3.4\times10^{-4}$ & $2.9\times10^{-4}$ & $2.9\times10^{-4}$ \\
\textsc{dp} & 5 & 3.54 & 0.71 & $6.9\times10^{-4}$ & $9.0\times10^{-4}$ & $9.5\times10^{-4}$ \\
\textsc{dp} & 5 & 5 & 1 & $1.3\times10^{-3}$ & $1.3\times10^{-3}$ & $2.6\times10^{-3}$ \\
\textsc{dp} & 5 & 7.07 & 1.4 & $2.0\times10^{-3}$ & $2.0\times10^{-3}$ & $6.5\times10^{-3}$ \\
\textsc{dp} & 5 & 10 & 2 & $2.7\times10^{-3}$ & $2.7\times10^{-3}$ & $1.6\times10^{-2}$ \\
\textsc{dp} & 5 & 14.14 & 2.8 & $2.5\times10^{-3}$ & $2.5\times10^{-3}$ & $4.4\times10^{-2}$ \\
\textsc{dp} & 5 & 20 & 4 & $2.5\times10^{-3}$ & $2.5\times10^{-3}$ & $7.0\times10^{-2}$ \\
\textsc{dp} & 6 & 1.5 & 0.25 & $1.3\times10^{-4}$ & $9.7\times10^{-5}$ & $9.7\times10^{-5}$ \\
\textsc{dp} & 6 & 2.12 & 0.35 & $2.6\times10^{-4}$ & $2.2\times10^{-4}$ & $2.2\times10^{-4}$ \\
\textsc{dp} & 6 & 3 & 0.5 & $6.1\times10^{-4}$ & $5.7\times10^{-4}$ & $5.8\times10^{-4}$ \\
\textsc{dp} & 6 & 4.24 & 0.71 & $1.0\times10^{-3}$ & $1.0\times10^{-3}$ & $1.5\times10^{-3}$ \\
\textsc{dp} & 6 & 6 & 1 & $1.6\times10^{-3}$ & $1.6\times10^{-3}$ & $4.0\times10^{-3}$ \\
\textsc{dp} & 6 & 8.49 & 1.4 & $2.5\times10^{-3}$ & $2.5\times10^{-3}$ & $8.8\times10^{-3}$ \\
\textsc{dp} & 6 & 12 & 2 & $2.5\times10^{-3}$ & $2.5\times10^{-3}$ & $2.8\times10^{-2}$ \\
\textsc{dp} & 6 & 16.97 & 2.8 & $2.4\times10^{-3}$ & $2.4\times10^{-3}$ & $5.5\times10^{-2}$ \\
\textsc{dp} & 6 & 24 & 4 & $2.5\times10^{-3}$ & $2.5\times10^{-3}$ & $7.3\times10^{-2}$ \\
\textsc{dp} & 7 & 1.75 & 0.25 & $2.0\times10^{-4}$ & $1.6\times10^{-4}$ & $1.6\times10^{-4}$ \\
\textsc{dp} & 7 & 2.47 & 0.35 & $4.2\times10^{-4}$ & $3.7\times10^{-4}$ & $3.7\times10^{-4}$ \\
\textsc{dp} & 7 & 3.5 & 0.5 & $8.8\times10^{-4}$ & $8.5\times10^{-4}$ & $9.0\times10^{-4}$ \\
\textsc{dp} & 7 & 4.95 & 0.71 & $1.2\times10^{-3}$ & $1.2\times10^{-3}$ & $2.3\times10^{-3}$ \\
\textsc{dp} & 7 & 7 & 1 & $1.9\times10^{-3}$ & $1.9\times10^{-3}$ & $5.6\times10^{-3}$ \\
\textsc{dp} & 7 & 9.9 & 1.4 & $2.5\times10^{-3}$ & $2.5\times10^{-3}$ & $1.5\times10^{-2}$ \\
\textsc{dp} & 7 & 14 & 2 & $2.3\times10^{-3}$ & $2.3\times10^{-3}$ & $3.9\times10^{-2}$ \\
\textsc{dp} & 7 & 19.8 & 2.8 & $2.5\times10^{-3}$ & $2.5\times10^{-3}$ & $6.8\times10^{-2}$ \\
\textsc{dp} & 7 & 28 & 4 & $2.5\times10^{-3}$ & $2.5\times10^{-3}$ & $7.5\times10^{-2}$ \\
\textsc{dp} & 8 & 2 & 0.25 & $2.9\times10^{-4}$ & $2.6\times10^{-4}$ & $2.6\times10^{-4}$ \\
\textsc{dp} & 8 & 2.83 & 0.35 & $5.5\times10^{-4}$ & $5.2\times10^{-4}$ & $5.5\times10^{-4}$ \\
\textsc{dp} & 8 & 4 & 0.5 & $8.4\times10^{-4}$ & $8.4\times10^{-4}$ & $1.2\times10^{-3}$ \\
\textsc{dp} & 8 & 5.66 & 0.71 & $1.3\times10^{-3}$ & $1.3\times10^{-3}$ & $3.0\times10^{-3}$ \\
\textsc{dp} & 8 & 8 & 1 & $2.2\times10^{-3}$ & $2.3\times10^{-3}$ & $8.0\times10^{-3}$ \\
\textsc{dp} & 8 & 11.31 & 1.4 & $2.4\times10^{-3}$ & $2.4\times10^{-3}$ & $1.8\times10^{-2}$ \\
\textsc{dp} & 8 & 16 & 2 & $2.3\times10^{-3}$ & $2.3\times10^{-3}$ & $5.3\times10^{-2}$ \\
\textsc{dp} & 8 & 22.63 & 2.8 & $2.5\times10^{-3}$ & $2.5\times10^{-3}$ & $6.8\times10^{-2}$ \\
\textsc{dp} & 8 & 32 & 4 & $2.5\times10^{-3}$ & $2.5\times10^{-3}$ & $7.7\times10^{-2}$ \\
\textsc{dph} & 1.4 & 0.35 & 0.25 & $6.8\times10^{-5}$ & $2.8\times10^{-5}$ & $2.8\times10^{-5}$ \\
\textsc{dph} & 1.4 & 0.49 & 0.35 & $6.8\times10^{-5}$ & $2.8\times10^{-5}$ & $2.8\times10^{-5}$ \\
\textsc{dph} & 1.4 & 0.7 & 0.5 & $6.8\times10^{-5}$ & $2.8\times10^{-5}$ & $2.8\times10^{-5}$ \\
\textsc{dph} & 1.4 & 0.99 & 0.71 & $6.8\times10^{-5}$ & $3.6\times10^{-5}$ & $3.6\times10^{-5}$ \\
\textsc{dph} & 1.4 & 1.4 & 1 & $6.8\times10^{-5}$ & $3.7\times10^{-5}$ & $3.7\times10^{-5}$ \\
\textsc{dph} & 1.4 & 1.98 & 1.4 & $7.9\times10^{-5}$ & $4.2\times10^{-5}$ & $4.2\times10^{-5}$ \\
\textsc{dph} & 1.4 & 2.8 & 2 & $2.2\times10^{-4}$ & $1.8\times10^{-4}$ & $1.8\times10^{-4}$ \\
\textsc{dph} & 1.4 & 3.96 & 2.8 & $7.1\times10^{-4}$ & $7.1\times10^{-4}$ & $1.0\times10^{-3}$ \\
\textsc{dph} & 1.4 & 5.6 & 4 & $1.6\times10^{-3}$ & $1.6\times10^{-3}$ & $3.5\times10^{-3}$ \\
\textsc{dph} & 2 & 0.5 & 0.25 & $6.7\times10^{-5}$ & $2.8\times10^{-5}$ & $2.8\times10^{-5}$ \\
\textsc{dph} & 2 & 0.71 & 0.35 & $6.8\times10^{-5}$ & $2.9\times10^{-5}$ & $2.9\times10^{-5}$ \\
\textsc{dph} & 2 & 1 & 0.5 & $6.8\times10^{-5}$ & $3.7\times10^{-5}$ & $3.7\times10^{-5}$ \\
\textsc{dph} & 2 & 1.41 & 0.7 & $6.8\times10^{-5}$ & $3.7\times10^{-5}$ & $3.7\times10^{-5}$ \\
\textsc{dph} & 2 & 2 & 1 & $8.7\times10^{-5}$ & $4.8\times10^{-5}$ & $4.8\times10^{-5}$ \\
\textsc{dph} & 2 & 2.83 & 1.4 & $2.6\times10^{-4}$ & $2.2\times10^{-4}$ & $2.2\times10^{-4}$ \\
\textsc{dph} & 2 & 4 & 2 & $7.7\times10^{-4}$ & $7.8\times10^{-4}$ & $1.2\times10^{-3}$ \\
\textsc{dph} & 2 & 5.66 & 2.8 & $1.6\times10^{-3}$ & $1.6\times10^{-3}$ & $3.6\times10^{-3}$ \\
\textsc{dph} & 2 & 8 & 4 & $2.4\times10^{-3}$ & $2.4\times10^{-3}$ & $9.5\times10^{-3}$ \\
\textsc{dph} & 3 & 0.75 & 0.25 & $6.8\times10^{-5}$ & $3.7\times10^{-5}$ & $3.7\times10^{-5}$ \\
\textsc{dph} & 3 & 1.06 & 0.35 & $6.8\times10^{-5}$ & $3.7\times10^{-5}$ & $3.7\times10^{-5}$ \\
\textsc{dph} & 3 & 1.5 & 0.5 & $7.2\times10^{-5}$ & $3.9\times10^{-5}$ & $3.9\times10^{-5}$ \\
\textsc{dph} & 3 & 2.12 & 0.71 & $1.2\times10^{-4}$ & $8.5\times10^{-5}$ & $8.5\times10^{-5}$ \\
\textsc{dph} & 3 & 3 & 1 & $4.2\times10^{-4}$ & $3.9\times10^{-4}$ & $3.9\times10^{-4}$ \\
\textsc{dph} & 3 & 4.24 & 1.4 & $1.0\times10^{-3}$ & $1.0\times10^{-3}$ & $1.6\times10^{-3}$ \\
\textsc{dph} & 3 & 6 & 2 & $1.6\times10^{-3}$ & $1.6\times10^{-3}$ & $4.2\times10^{-3}$ \\
\textsc{dph} & 3 & 8.49 & 2.8 & $2.6\times10^{-3}$ & $2.6\times10^{-3}$ & $1.0\times10^{-2}$ \\
\textsc{dph} & 3 & 12 & 4 & $2.8\times10^{-3}$ & $2.8\times10^{-3}$ & $2.7\times10^{-2}$ \\
\textsc{dph} & 4 & 1 & 0.25 & $6.9\times10^{-5}$ & $3.8\times10^{-5}$ & $3.8\times10^{-5}$ \\
\textsc{dph} & 4 & 1.41 & 0.35 & $7.8\times10^{-5}$ & $4.2\times10^{-5}$ & $4.2\times10^{-5}$ \\
\textsc{dph} & 4 & 2 & 0.5 & $1.4\times10^{-4}$ & $1.0\times10^{-4}$ & $1.0\times10^{-4}$ \\
\textsc{dph} & 4 & 2.83 & 0.71 & $4.1\times10^{-4}$ & $3.7\times10^{-4}$ & $3.7\times10^{-4}$ \\
\textsc{dph} & 4 & 4 & 1 & $9.2\times10^{-4}$ & $9.2\times10^{-4}$ & $1.4\times10^{-3}$ \\
\textsc{dph} & 4 & 5.66 & 1.4 & $1.6\times10^{-3}$ & $1.6\times10^{-3}$ & $3.8\times10^{-3}$ \\
\textsc{dph} & 4 & 8 & 2 & $2.4\times10^{-3}$ & $2.4\times10^{-3}$ & $8.9\times10^{-3}$ \\
\textsc{dph} & 4 & 11.31 & 2.8 & $2.7\times10^{-3}$ & $2.7\times10^{-3}$ & $2.2\times10^{-2}$ \\
\textsc{dph} & 4 & 16 & 4 & $2.5\times10^{-3}$ & $2.5\times10^{-3}$ & $5.0\times10^{-2}$ \\
\textsc{dph} & 5 & 1.25 & 0.25 & $8.2\times10^{-5}$ & $4.7\times10^{-5}$ & $4.7\times10^{-5}$ \\
\textsc{dph} & 5 & 1.77 & 0.35 & $1.4\times10^{-4}$ & $9.8\times10^{-5}$ & $9.8\times10^{-5}$ \\
\textsc{dph} & 5 & 2.5 & 0.5 & $3.3\times10^{-4}$ & $2.9\times10^{-4}$ & $2.9\times10^{-4}$ \\
\textsc{dph} & 5 & 3.54 & 0.71 & $6.7\times10^{-4}$ & $8.7\times10^{-4}$ & $9.3\times10^{-4}$ \\
\textsc{dph} & 5 & 5 & 1 & $1.3\times10^{-3}$ & $1.3\times10^{-3}$ & $2.6\times10^{-3}$ \\
\textsc{dph} & 5 & 7.07 & 1.4 & $2.0\times10^{-3}$ & $2.0\times10^{-3}$ & $6.1\times10^{-3}$ \\
\textsc{dph} & 5 & 10 & 2 & $2.7\times10^{-3}$ & $2.7\times10^{-3}$ & $1.6\times10^{-2}$ \\
\textsc{dph} & 5 & 14.14 & 2.8 & $2.5\times10^{-3}$ & $2.5\times10^{-3}$ & $4.6\times10^{-2}$ \\
\textsc{dph} & 5 & 20 & 4 & $2.6\times10^{-3}$ & $2.6\times10^{-3}$ & $7.1\times10^{-2}$ \\
\textsc{dph} & 6 & 1.5 & 0.25 & $1.3\times10^{-4}$ & $9.3\times10^{-5}$ & $9.3\times10^{-5}$ \\
\textsc{dph} & 6 & 2.12 & 0.35 & $2.5\times10^{-4}$ & $2.1\times10^{-4}$ & $2.1\times10^{-4}$ \\
\textsc{dph} & 6 & 3 & 0.5 & $6.1\times10^{-4}$ & $5.7\times10^{-4}$ & $5.8\times10^{-4}$ \\
\textsc{dph} & 6 & 4.24 & 0.71 & $1.1\times10^{-3}$ & $1.1\times10^{-3}$ & $1.5\times10^{-3}$ \\
\textsc{dph} & 6 & 6 & 1 & $1.5\times10^{-3}$ & $1.5\times10^{-3}$ & $4.1\times10^{-3}$ \\
\textsc{dph} & 6 & 8.49 & 1.4 & $2.5\times10^{-3}$ & $2.5\times10^{-3}$ & $9.8\times10^{-3}$ \\
\textsc{dph} & 6 & 12 & 2 & $2.6\times10^{-3}$ & $2.6\times10^{-3}$ & $2.5\times10^{-2}$ \\
\textsc{dph} & 6 & 16.97 & 2.8 & $2.4\times10^{-3}$ & $2.4\times10^{-3}$ & $5.9\times10^{-2}$ \\
\textsc{dph} & 6 & 24 & 4 & $2.5\times10^{-3}$ & $2.5\times10^{-3}$ & $7.5\times10^{-2}$ \\
\textsc{dph} & 7 & 1.75 & 0.25 & $2.0\times10^{-4}$ & $1.6\times10^{-4}$ & $1.6\times10^{-4}$ \\
\textsc{dph} & 7 & 2.47 & 0.35 & $4.0\times10^{-4}$ & $3.6\times10^{-4}$ & $3.6\times10^{-4}$ \\
\textsc{dph} & 7 & 3.5 & 0.5 & $8.8\times10^{-4}$ & $8.4\times10^{-4}$ & $9.1\times10^{-4}$ \\
\textsc{dph} & 7 & 4.95 & 0.71 & $1.2\times10^{-3}$ & $1.2\times10^{-3}$ & $2.3\times10^{-3}$ \\
\textsc{dph} & 7 & 7 & 1 & $1.9\times10^{-3}$ & $1.9\times10^{-3}$ & $5.6\times10^{-3}$ \\
\textsc{dph} & 7 & 9.9 & 1.4 & $2.6\times10^{-3}$ & $2.6\times10^{-3}$ & $1.4\times10^{-2}$ \\
\textsc{dph} & 7 & 14 & 2 & $2.4\times10^{-3}$ & $2.4\times10^{-3}$ & $4.2\times10^{-2}$ \\
\textsc{dph} & 7 & 19.8 & 2.8 & $2.5\times10^{-3}$ & $2.5\times10^{-3}$ & $6.9\times10^{-2}$ \\
\textsc{dph} & 7 & 28 & 4 & $2.6\times10^{-3}$ & $2.6\times10^{-3}$ & $8.0\times10^{-2}$ \\
\textsc{dph} & 8 & 2 & 0.25 & $3.0\times10^{-4}$ & $2.6\times10^{-4}$ & $2.6\times10^{-4}$ \\
\textsc{dph} & 8 & 2.83 & 0.35 & $5.6\times10^{-4}$ & $5.2\times10^{-4}$ & $5.4\times10^{-4}$ \\
\textsc{dph} & 8 & 4 & 0.5 & $8.4\times10^{-4}$ & $8.3\times10^{-4}$ & $1.2\times10^{-3}$ \\
\textsc{dph} & 8 & 5.66 & 0.71 & $1.3\times10^{-3}$ & $1.3\times10^{-3}$ & $2.9\times10^{-3}$ \\
\textsc{dph} & 8 & 8 & 1 & $2.2\times10^{-3}$ & $2.2\times10^{-3}$ & $7.7\times10^{-3}$ \\
\textsc{dph} & 8 & 11.31 & 1.4 & $2.4\times10^{-3}$ & $2.4\times10^{-3}$ & $2.1\times10^{-2}$ \\
\textsc{dph} & 8 & 16 & 2 & $2.3\times10^{-3}$ & $2.3\times10^{-3}$ & $4.8\times10^{-2}$ \\
\textsc{dph} & 8 & 22.63 & 2.8 & $2.5\times10^{-3}$ & $2.5\times10^{-3}$ & $7.0\times10^{-2}$ \\
\textsc{dph} & 8 & 32 & 4 & $2.5\times10^{-3}$ & $2.5\times10^{-3}$ & $7.8\times10^{-2}$ \\
\textsc{gen} & 2 & 0.5 & 0.25 & $6.8\times10^{-5}$ & $2.8\times10^{-5}$ & $2.8\times10^{-5}$ \\
\textsc{gen} & 2 & 0.71 & 0.35 & $6.8\times10^{-5}$ & $2.9\times10^{-5}$ & $2.9\times10^{-5}$ \\
\textsc{gen} & 2 & 1 & 0.5 & $6.8\times10^{-5}$ & $3.7\times10^{-5}$ & $3.7\times10^{-5}$ \\
\textsc{gen} & 2 & 1.41 & 0.7 & $6.8\times10^{-5}$ & $3.8\times10^{-5}$ & $3.8\times10^{-5}$ \\
\textsc{gen} & 2 & 2 & 1 & $8.6\times10^{-5}$ & $4.7\times10^{-5}$ & $4.7\times10^{-5}$ \\
\textsc{gen} & 2 & 2.83 & 1.4 & $2.5\times10^{-4}$ & $2.2\times10^{-4}$ & $2.2\times10^{-4}$ \\
\textsc{gen} & 2 & 4 & 2 & $7.6\times10^{-4}$ & $7.7\times10^{-4}$ & $1.1\times10^{-3}$ \\
\textsc{gen} & 2 & 5.66 & 2.8 & $1.6\times10^{-3}$ & $1.6\times10^{-3}$ & $3.8\times10^{-3}$ \\
\textsc{gen} & 2 & 8 & 4 & $2.4\times10^{-3}$ & $2.4\times10^{-3}$ & $9.7\times10^{-3}$ \\
\textsc{gen} & 3 & 0.75 & 0.25 & $6.8\times10^{-5}$ & $3.7\times10^{-5}$ & $3.7\times10^{-5}$ \\
\textsc{gen} & 3 & 1.06 & 0.35 & $6.8\times10^{-5}$ & $3.7\times10^{-5}$ & $3.7\times10^{-5}$ \\
\textsc{gen} & 3 & 1.5 & 0.5 & $7.2\times10^{-5}$ & $3.8\times10^{-5}$ & $3.8\times10^{-5}$ \\
\textsc{gen} & 3 & 2.12 & 0.71 & $1.2\times10^{-4}$ & $8.0\times10^{-5}$ & $8.0\times10^{-5}$ \\
\textsc{gen} & 3 & 3 & 1 & $4.0\times10^{-4}$ & $3.7\times10^{-4}$ & $3.7\times10^{-4}$ \\
\textsc{gen} & 3 & 4.24 & 1.4 & $9.9\times10^{-4}$ & $1.0\times10^{-3}$ & $1.6\times10^{-3}$ \\
\textsc{gen} & 3 & 6 & 2 & $1.7\times10^{-3}$ & $1.7\times10^{-3}$ & $4.3\times10^{-3}$ \\
\textsc{gen} & 3 & 8.49 & 2.8 & $2.7\times10^{-3}$ & $2.7\times10^{-3}$ & $1.1\times10^{-2}$ \\
\textsc{gen} & 3 & 12 & 4 & $2.8\times10^{-3}$ & $2.8\times10^{-3}$ & $2.9\times10^{-2}$ \\
\textsc{gen} & 4 & 1 & 0.25 & $6.8\times10^{-5}$ & $3.7\times10^{-5}$ & $3.7\times10^{-5}$ \\
\textsc{gen} & 4 & 1.41 & 0.35 & $7.7\times10^{-5}$ & $4.1\times10^{-5}$ & $4.1\times10^{-5}$ \\
\textsc{gen} & 4 & 2 & 0.5 & $1.3\times10^{-4}$ & $9.8\times10^{-5}$ & $9.8\times10^{-5}$ \\
\textsc{gen} & 4 & 2.83 & 0.71 & $4.0\times10^{-4}$ & $3.7\times10^{-4}$ & $3.7\times10^{-4}$ \\
\textsc{gen} & 4 & 4 & 1 & $8.8\times10^{-4}$ & $1.1\times10^{-3}$ & $1.3\times10^{-3}$ \\
\textsc{gen} & 4 & 5.66 & 1.4 & $1.6\times10^{-3}$ & $1.6\times10^{-3}$ & $3.7\times10^{-3}$ \\
\textsc{gen} & 4 & 8 & 2 & $2.4\times10^{-3}$ & $2.4\times10^{-3}$ & $8.4\times10^{-3}$ \\
\textsc{gen} & 4 & 11.31 & 2.8 & $2.8\times10^{-3}$ & $2.8\times10^{-3}$ & $2.7\times10^{-2}$ \\
\textsc{gen} & 4 & 16 & 4 & $2.6\times10^{-3}$ & $2.6\times10^{-3}$ & $5.8\times10^{-2}$ \\
\textsc{gen} & 5 & 1.25 & 0.25 & $8.1\times10^{-5}$ & $4.6\times10^{-5}$ & $4.6\times10^{-5}$ \\
\textsc{gen} & 5 & 1.77 & 0.35 & $1.3\times10^{-4}$ & $9.5\times10^{-5}$ & $9.5\times10^{-5}$ \\
\textsc{gen} & 5 & 2.5 & 0.5 & $3.2\times10^{-4}$ & $2.8\times10^{-4}$ & $2.8\times10^{-4}$ \\
\textsc{gen} & 5 & 3.54 & 0.71 & $6.6\times10^{-4}$ & $8.5\times10^{-4}$ & $8.8\times10^{-4}$ \\
\textsc{gen} & 5 & 5 & 1 & $1.3\times10^{-3}$ & $1.3\times10^{-3}$ & $2.6\times10^{-3}$ \\
\textsc{gen} & 5 & 7.07 & 1.4 & $2.0\times10^{-3}$ & $2.0\times10^{-3}$ & $6.1\times10^{-3}$ \\
\textsc{gen} & 5 & 10 & 2 & $2.8\times10^{-3}$ & $2.8\times10^{-3}$ & $1.6\times10^{-2}$ \\
\textsc{gen} & 5 & 14.14 & 2.8 & $2.6\times10^{-3}$ & $2.6\times10^{-3}$ & $4.5\times10^{-2}$ \\
\textsc{gen} & 5 & 20 & 4 & $2.6\times10^{-3}$ & $2.6\times10^{-3}$ & $7.3\times10^{-2}$ \\
\textsc{gen} & 6 & 1.5 & 0.25 & $1.2\times10^{-4}$ & $9.1\times10^{-5}$ & $9.1\times10^{-5}$ \\
\textsc{gen} & 6 & 2.12 & 0.35 & $2.5\times10^{-4}$ & $2.1\times10^{-4}$ & $2.1\times10^{-4}$ \\
\textsc{gen} & 6 & 3 & 0.5 & $5.9\times10^{-4}$ & $5.6\times10^{-4}$ & $5.7\times10^{-4}$ \\
\textsc{gen} & 6 & 4.24 & 0.71 & $1.0\times10^{-3}$ & $1.0\times10^{-3}$ & $1.5\times10^{-3}$ \\
\textsc{gen} & 6 & 6 & 1 & $1.5\times10^{-3}$ & $1.5\times10^{-3}$ & $3.8\times10^{-3}$ \\
\textsc{gen} & 6 & 8.49 & 1.4 & $2.6\times10^{-3}$ & $2.6\times10^{-3}$ & $9.6\times10^{-3}$ \\
\textsc{gen} & 6 & 12 & 2 & $2.6\times10^{-3}$ & $2.6\times10^{-3}$ & $2.6\times10^{-2}$ \\
\textsc{gen} & 6 & 16.97 & 2.8 & $2.5\times10^{-3}$ & $2.5\times10^{-3}$ & $6.1\times10^{-2}$ \\
\textsc{gen} & 6 & 24 & 4 & $2.6\times10^{-3}$ & $2.6\times10^{-3}$ & $7.7\times10^{-2}$ \\
\textsc{gen} & 7 & 1.75 & 0.25 & $2.0\times10^{-4}$ & $1.6\times10^{-4}$ & $1.6\times10^{-4}$ \\
\textsc{gen} & 7 & 2.47 & 0.35 & $4.0\times10^{-4}$ & $3.7\times10^{-4}$ & $3.7\times10^{-4}$ \\
\textsc{gen} & 7 & 3.5 & 0.5 & $7.5\times10^{-4}$ & $8.6\times10^{-4}$ & $9.4\times10^{-4}$ \\
\textsc{gen} & 7 & 4.95 & 0.71 & $1.1\times10^{-3}$ & $1.1\times10^{-3}$ & $2.2\times10^{-3}$ \\
\textsc{gen} & 7 & 7 & 1 & $1.9\times10^{-3}$ & $1.9\times10^{-3}$ & $5.4\times10^{-3}$ \\
\textsc{gen} & 7 & 9.9 & 1.4 & $2.6\times10^{-3}$ & $2.6\times10^{-3}$ & $1.5\times10^{-2}$ \\
\textsc{gen} & 7 & 14 & 2 & $2.4\times10^{-3}$ & $2.5\times10^{-3}$ & $4.2\times10^{-2}$ \\
\textsc{gen} & 7 & 19.8 & 2.8 & $2.5\times10^{-3}$ & $2.5\times10^{-3}$ & $6.8\times10^{-2}$ \\
\textsc{gen} & 7 & 28 & 4 & $2.5\times10^{-3}$ & $2.5\times10^{-3}$ & $7.8\times10^{-2}$ \\
\textsc{gen} & 8 & 2 & 0.25 & $2.9\times10^{-4}$ & $2.6\times10^{-4}$ & $2.6\times10^{-4}$ \\
\textsc{gen} & 8 & 2.83 & 0.35 & $5.7\times10^{-4}$ & $5.3\times10^{-4}$ & $5.5\times10^{-4}$ \\
\textsc{gen} & 8 & 4 & 0.5 & $8.3\times10^{-4}$ & $1.1\times10^{-3}$ & $1.2\times10^{-3}$ \\
\textsc{gen} & 8 & 5.66 & 0.71 & $1.3\times10^{-3}$ & $1.3\times10^{-3}$ & $2.9\times10^{-3}$ \\
\textsc{gen} & 8 & 8 & 1 & $2.3\times10^{-3}$ & $2.3\times10^{-3}$ & $7.8\times10^{-3}$ \\
\textsc{gen} & 8 & 11.31 & 1.4 & $2.5\times10^{-3}$ & $2.5\times10^{-3}$ & $1.9\times10^{-2}$ \\
\textsc{gen} & 8 & 16 & 2 & $2.4\times10^{-3}$ & $2.4\times10^{-3}$ & $5.2\times10^{-2}$ \\
\textsc{gen} & 8 & 22.63 & 2.8 & $2.5\times10^{-3}$ & $2.5\times10^{-3}$ & $6.7\times10^{-2}$ \\
\textsc{gen} & 8 & 32 & 4 & $2.6\times10^{-3}$ & $2.6\times10^{-3}$ & $8.2\times10^{-2}$ \\
\end{longtable}

\bibliographystyle{unsrtnat-hep}
\bibliography{refs}

\end{document}